\documentclass{aastex631}

\newcommand{\hours}{\ensuremath{^\mathrm{h}}}
\newcommand{\minutes}{\ensuremath{^\mathrm{m}}}

\newcommand{\hst}{\textit{HST}}
\newcommand{\jwst}{\textit{JWST}}
\newcommand{\pencil}{\textsc{pencil}}
\newcommand{\hlfred}{\texttt{HLFRED}}
\newcommand{\pds}{\textmd{PRIMER NIRCam}}

\shorttitle{The JWST PRIMER Treasury Fields}
\shortauthors{Magee et. al.}

\begin{document}

\title{JWST PRIMER Data Release: deep and wide NIRCam+MIRI imaging covering the COSMOS and UDS JWST/HST Treasury extragalactic survey fields}

\correspondingauthor{Daniel K. Magee}
\email{dmagee@ucsc.edu}
\author[0000-0002-6668-2011]{Daniel K. Magee}
\affiliation{UCO/Lick Observatory, University of California, Santa Cruz, CA 95064, USA}
\author[0000-0003-4528-5639]{Pablo G. P\'{e}rez-Gonz\'{a}lez}
\affiliation{Centro de Astrobiolog\'ia (CAB), CSIC-INTA, Ctra. de Ajalvir km 4, Torrej\'on de Ardoz, E-28850, Madrid, Spain}
\author[0000-0002-8096-2837]{Garth D. Illingworth}
\affiliation{UCO/Lick Observatory, University of California, Santa Cruz, CA 95064, USA}
\author[0000-0002-1404-5950]{James S. Dunlop}
\affiliation{Institute for Astronomy, University of Edinburgh, Royal Observatory, Edinburgh, EH9 3HJ, UK}
\author[0000-0001-9440-8872]{Norman A. Grogin}
\affiliation{Space Telescope Science Institute, 3700 San Martin Drive, Baltimore, MD 21218, USA}
\author[0000-0003-4368-3326]{Derek J. McLeod}
\affiliation{Institute for Astronomy, University of Edinburgh, Royal Observatory, Edinburgh, EH9 3HJ, UK}
\author[0000-0003-3917-1678]{Rebecca A. A. Bowler}
\affiliation{Jodrell Bank Centre for Astrophysics, Department of Physics and Astronomy, School of Natural Sciences, The University of Manchester, Manchester, M13 9PL, UK}
\author[0000-0002-1482-5818]{Adam C. Carnall}
\affiliation{Institute for Astronomy, University of Edinburgh, Royal Observatory, Edinburgh, EH9 3HJ, UK}
\author[0000-0002-3736-476X]{Fergus Cullen}
\affiliation{Institute for Astronomy, University of Edinburgh, Royal Observatory, Edinburgh, EH9 3HJ, UK}
\author[0000-0001-5414-5131]{Mark Dickinson}
\affiliation{NSF National Optical-Infrared Astronomy Research Laboratory, 950 N. Cherry Ave., Tucson, AZ 85719, USA}
\author[0000-0002-7622-0208]{Callum T. Donnan}
\affiliation{NSF National Optical-Infrared Astronomy Research Laboratory, 950 N. Cherry Ave., Tucson, AZ 85719, USA}
\author[0000-0001-7782-7071]{Richard S. Ellis}
\affiliation{Department of Physics and Astronomy, University College London, Gower Street, London, WC1E 6BT, UK}
\author[0000-0001-7113-2738]{Henry C. Ferguson}
\affiliation{Space Telescope Science Institute, 3700 San Martin Drive, Baltimore, MD 21218, USA}
\author[0000-0003-3820-2823]{Adriano Fontana}
\affiliation{INAF - Osservatorio Astronomico di Roma, via Frascati 33, 00078, Monte Porzio Catone, Rome, Italy}
\author[0000-0002-5537-8110]{Allison Kirkpatrick}
\affiliation{Department of Physics \& Astronomy, University of Kansas, Lawrence, KS 66045, USA}
\author[0000-0002-6610-2048]{Anton M. Koekemoer}
\affiliation{Space Telescope Science Institute, 3700 San Martin Drive, Baltimore, MD 21218, USA}
\author[0000-0002-3407-1785]{Charlotte A. Mason}
\affiliation{Cosmic DAWN Center, Niels Bohr Institute, University of Copenhagen, Jagtvej 128, K\o benhavn N, DK-2200, Denmark}
\author[0009-0005-9742-2318]{Ross J. McLure}
\affiliation{Institute for Astronomy, University of Edinburgh, Royal Observatory, Edinburgh, EH9 3HJ, UK}
\author[0000-0001-7503-8482]{Casey Papovich}
\affiliation{Texas A\&M University
College Station, Texas, 77843-4242, USA}
\author[0000-0002-9334-8705]{Paola Santini}
\affiliation{INAF - Osservatorio Astronomico di Roma, via Frascati 33, 00078, Monte Porzio Catone, Rome, Italy}
\author[0000-0001-9328-3991]{Omar Almaini}
\affiliation{School of Physics and Astronomy, University of Nottingham, University Park, Nottingham, NG7 2RD, UK}
\author[0000-0002-9921-9218]{Micaela Bagley}
\affiliation{Department of Astronomy, The University of Texas at Austin, Austin, TX, USA}
\affiliation{Astrophysics Science Division, NASA Goddard Space Flight Center, 8800 Greenbelt Rd., Greenbelt, MD 20771, USA}
\author[0000-0003-0629-8074]{Ryan Begley}
\affiliation{Armagh Observatory and Planetarium, College Hill, Armagh, BT61 9DG, N. Ireland, UK}
\affiliation{Institute for Astronomy, University of Edinburgh, Royal Observatory, Edinburgh, EH9 3HJ, UK}
\author[0000-0002-4989-2471]{Rychard Bouwens}
\affiliation{Leiden Observatory, Leiden University, PO Box 9513, 2300~RA Leiden, The Netherlands}
\author[0000-0001-5081-4801]{Philip N. Best}
\affiliation{Institute for Astronomy, University of Edinburgh, Royal Observatory, Edinburgh, EH9 3HJ, UK}
\author[0000-0003-2680-005X]{Gabriel Brammer}
\affiliation{Cosmic DAWN Center, Niels Bohr Institute, University of Copenhagen, Jagtvej 128, K\o benhavn N, DK-2200, Denmark}
\author[0009-0003-4774-3389]{Malcolm N. Bremer}
\affiliation{Astrophysics Group, School of Physics, University of Bristol, Tyndall Avenue, Bristol, BS8 1TL, UK}
\author[0000-0001-9875-8263]{Marco Castellano}
\affiliation{INAF - Osservatorio Astronomico di Roma, via Frascati 33, 00078, Monte Porzio Catone, Rome, Italy}
\author[0000-0001-8551-071X]{Yingjie Cheng}
\affiliation{Department of Astronomy, University of Washington, Seattle, WA 98195, USA}
\author[0000-0002-7031-2865]{Sam E. Cutler}
\affiliation{Department of Astronomy, University of Massachusetts, Amherst, MA 01003, USA}
\author[0000-0003-2842-9434]{Romeel Dav\'e} 
\affiliation{Institute for Astronomy, University of Edinburgh, Royal Observatory, Edinburgh, EH9 3HJ, UK}
\author[0000-0001-8460-1564]{Pratika Dayal}
\affiliation{Canadian Institute for Theoretical Astrophysics, 60 St George St, University of Toronto, Toronto, ON M5S 3H8, Canada}
\affiliation{David A. Dunlap Department of Astronomy and Astrophysics, University of Toronto, 50 St George St, Toronto, ON M5S 3H4, Canada }
\author[0000-0001-6889-8388]{Kenneth J. Duncan}
\affiliation{Institute for Astronomy, University of Edinburgh, Royal Observatory, Edinburgh, EH9 3HJ, UK}
\author[0000-0002-9400-7312]{Andrea Ferrara}
\affiliation{Scuola Normale Superiore,  Piazza dei Cavalieri 7, Pisa, I-56126, Italy}
\affiliation{Centro B. Segre, Accademia Nazionale dei Lincei, Via della Lungara, 10, Rome, I-00165, Italy}
\author[0000-0001-8519-1130]{Steven L. Finkelstein}
\affiliation{Department of Astronomy, The University of Texas at Austin, Austin, TX, USA}
\affiliation{Cosmic Frontier Center, The University of Texas at Austin, Austin, TX, USA}
\author[0000-0003-2098-9568]{Jonathan P. Gardner}
\affiliation{Sciences and Exploration Directorate, NASA Goddard Space Flight Center, 8800 Greenbelt Rd, Greenbelt, MD 20771, USA}
\author[0000-0002-7200-8293]{Simona Gallerani}
\affiliation{Scuola Normale Superiore di Pisa, Piazza dei Cavalieri 7, 56126, Pisa, Italy}
\author[0000-0002-7831-8751]{Mauro Giavalisco}
\affiliation{Department of Astronomy, University of Massachusetts, Amherst, MA 01003, USA}
\author[0000-0001-6763-5551]{Massissilia L. Hamadouche}
\affiliation{Department of Astronomy, University of Massachusetts, Amherst, MA 01003, USA}
\author[0000-0002-6047-430X]{Yuichi Harikane}
\affiliation{Institute for Cosmic Ray Research, The University of Tokyo, 5-1-5 Kashiwanoha, Kashiwa, Chiba 277-8582, Japan}
\affiliation{Department of Astronomy, Kyoto University, Kitashirakawa-Oiwake-cho, Sakyo-ku, Kyoto, Kyoto 606-8502, Japan}
\author[0009-0006-7827-007X]{Guillaume Hewitt}
\affiliation{School of Physics and Astronomy, University of Nottingham, University Park, Nottingham, NG7 2RD, UK}
\author[0000-0002-3736-476X]{Isaac J. B. Holst}
\affiliation{Institute for Astronomy, University of Edinburgh, Royal Observatory, Edinburgh, EH9 3HJ, UK}
\author[0000-0003-1187-4240]{Intae Jung}
\affiliation{Department of Astronomy and Space Science, Chungbuk National University, Cheongju, 28644, Republic of Korea}
\author[0000-0001-5956-7843]{Sadegh Khochfar}
\affiliation{Institute for Astronomy, University of Edinburgh, Royal Observatory, Edinburgh, EH9 3HJ, UK}
\author[0000-0002-8360-3880]{Dale D. Kocevski}
\affiliation{Department of Physics and Astronomy, Colby College, Waterville, ME 04901, USA}
\author[0000-0001-7459-6335]{Nicolas Laporte}
\affiliation{Aix Marseille Univ., CNRS, CNES, LAM (Laboratoire d’Astrophysique de Marseille), Marseille, France}
\author[0000-0003-1581-7825]{Ray A. Lucas}
\affiliation{Space Telescope Science Institute, 3700 San Martin Drive, Baltimore, MD 21218, USA}
\author[0000-0002-6777-6490]{Benjamin Magnelli}
\affiliation{Université Paris-Saclay, Université Paris Cité, CEA, CNRS, AIM, 91191 Gif-sur-Yvette, France}
\author[0000-0002-8163-080X]{David T. Maltby}
\affiliation{School of Physics and Astronomy, University of Nottingham, University Park, Nottingham, NG7 2RD, UK}
\author[0000-0001-6870-8900]{Emiliano Merlin}
\affiliation{INAF - Osservatorio Astronomico di Roma, via Frascati 33, 00078, Monte Porzio Catone, Rome, Italy}
\affiliation{INAF -Osservatorio Astronomico di Padova, vicolo dell'Osservatorio 5, Padova, Italy}
\author[0000-0002-2281-2785]{Bo Milvang-Jensen}
\affiliation{Cosmic DAWN Center, Niels Bohr Institute, University of Copenhagen, Jagtvej 128, K\o benhavn N, DK-2200, Denmark}
\author[0000-0001-5851-6649]{Pascal A. Oesch}
\affiliation{Department of Astronomy, University of Geneva, Chemin Pegasi 51, 1290 Versoix, Switzerland}
\affiliation{Cosmic DAWN Center, Niels Bohr Institute, University of Copenhagen, Jagtvej 128, K\o benhavn N, DK-2200, Denmark}
\affiliation{Niels Bohr Institute, University of Copenhagen, Jagtvej 128, 2200 Copenhagen N, Denmark}
\author[0000-0002-1049-6658]{Masami Ouchi}
\affiliation{National Astronomical Observatory of Japan, 2-21-1 Osawa, Mitaka, Tokyo 181-8588, Japan}
\affiliation{Institute for Cosmic Ray Research, The University of Tokyo, 5-1-5 Kashiwanoha, Kashiwa, Chiba 277-8582, Japan}
\affiliation{Department of Astronomical Science, SOKENDAI (The Graduate University for Advanced Studies), 2-21-1 Osawa, Mitaka, Tokyo, 181-8588, Japan}
\affiliation{Kavli Institute for the Physics and Mathematics of the Universe (WPI), The University of Tokyo, 5-1-5 Kashiwanoha, Kashiwa, Chiba, 277-8583, Japan}
\author[0000-0003-4196-0617]{Camilla Pacifici}
\affiliation{Space Telescope Science Institute, 3700 San Martin Drive, Baltimore, MD 21218, USA}
\author[0000-0003-1455-8788]{Molly Peeples}
\affiliation{Space Telescope Science Institute, 3700 San Martin Drive, Baltimore, MD 21218, USA}
\author[0000-0001-8940-6768]{Laura Pentericci}
\affiliation{INAF - Osservatorio Astronomico di Roma, via Frascati 33, 00078, Monte Porzio Catone, Rome, Italy}
\author[0009-0003-5303-6920]{Corey Pirie}
\affiliation{Institute for Astronomy, University of Edinburgh, Royal Observatory, Edinburgh, EH9 3HJ, UK}
\author[0000-0003-3382-5941]{Nor Pirzkal}
\affiliation{Space Telescope Science Institute, 3700 San Martin Drive, Baltimore, MD 21218, USA}
\author[0000-0001-8592-2706]{Alexandra Pope}
\affiliation{Department of Astronomy, University of Massachusetts, Amherst, MA 01003, USA}
\author[0000-0002-0932-4330]{John P. Pye}
\affiliation{School of Physics \& Astronomy, University of Leicester, Space Park Leicester, 92 Corporation Road, Leicester, LE4 5SP, UK}
\author[0000-0001-9687-4973]{Naveen A. Reddy}
\affiliation{Department of Physics and Astronomy, University of California, 
Riverside, 900 University Avenue, Riverside, CA 92521, USA}
\author[0000-0002-4271-0364]{Brant E. Robertson}
\affiliation{Department of Astronomy and Astrophysics, University of California, Santa Cruz, 1156 High Street, Santa Cruz, CA 95064, USA}
\author[0000-0003-3509-4855] {Alice E. Shapley}
\affiliation{Department of Physics \& Astronomy, University of California, 430 Portola Plaza, Los Angeles, CA 90095, USA}
\author[0000-0001-8034-7802]{Renske Smit}
\affiliation{Astrophysics Research Institute, Liverpool John Moores University, 146 Brownlow Hill, Liverpool, L3 5RF, UK}
\author[0000-0002-6748-6821]{Rachel S.~Somerville}
\affiliation{Center for Computational Astrophysics, Flatiron Institute, 162 5th Avenue, New York, NY 10010, USA}
\author[0000-0001-7768-5309]{Mauro Stefanon}
\affiliation{Departament d'Astronomia i Astrof\`isica, Universitat de Val\`encia, Av. Vicent Andrés Estellés, 19, E-46100 Burjassot, Val\`encia,  Spain}
\affiliation{Unidad Asociada CSIC `Grupo de Astrof\'isica Extragal\'actica y Cosmolog\'ia' (Instituto de F\'isica de Cantabria - Universitat de Val\`encia), Spain}
\author[0000-0001-8776-0958]{Laurence Tresse}
\affiliation{Aix Marseille Univ., CNRS, CNES, LAM (Laboratoire d’Astrophysique de Marseille), Marseille, France}
\author[0009-0003-6128-2347]{Tikkanen V. Tuomo}
\affiliation{School of Physics \& Astronomy, University of Leicester, Space Park Leicester, 92 Corporation Road, Leicester, LE4 5SP, UK}
\author[0000-0001-5434-5942]{Paul P.~van der Werf}
\affiliation{Leiden Observatory, Leiden University, PO Box 9513, 2300~RA Leiden, The Netherlands}
\author[0000-0001-7160-3632]{Katherine E. Whitaker}
\affiliation{Department of Astronomy, University of Massachusetts, Amherst, MA 01003, USA}
\affiliation{Cosmic DAWN Center, Niels Bohr Institute, University of Copenhagen, Jagtvej 128, K\o benhavn N, DK-2200, Denmark}
\author[0000-0003-3903-6935]{Stephen M.~Wilkins}
\affiliation{Astronomy Centre, University of Sussex, Falmer, Brighton, BN1 9QH, UK}
\author[0000-0002-1369-6452]{Callum Witten}
\affiliation{Kavli Institute for Cosmology, University of Cambridge, Madingley Road, Cambridge, CB3 0HA, UK}
\affiliation{Cavendish Laboratory, University of Cambridge, 19 JJ Thomson Avenue, Cambridge, CB3 0HE, UK}
\author[0000-0001-7416-7936]{Gillian S. Wright}
\affiliation{UK Astronomy Technology Centre, Royal Observatory Edinburgh, Blackford Hill, Edinburgh, EH9 3HJ, UK} 
\author[0000-0001-7956-9758]{Stuart Wyithe}
\affiliation{The Australian National University, Canberra, ACT 2601, Australia}
\author[0000-0003-3466-035X]{{L. Y. Aaron} {Yung}}
\affiliation{Space Telescope Science Institute, 3700 San Martin Drive, Baltimore, MD 21218, USA}
\affiliation{Institute of Astronomy and Department of Physics, National Tsing Hua University, Hsinchu 30013, Taiwan}

\begin{abstract}
We have submitted to the Barbara A. Mikulski Archive for Space Telescopes (MAST) the final imaging data release for the {\it JWST} PRIMER (Public Release IMaging for Extragalactic Research) project (\jwst{} program GO-1837) covering the central (i.e. {\it HST} CANDELS) regions of the equatorial COSMOS and UDS extragalactic survey fields. The release combines exposures from \jwst{}'s Near Infrared Camera (NIRCam) and its Mid-Infrared Instrument (MIRI), taken between July 2022 and July 2024. 
The PRIMER NIRCam dataset includes 8 bands (F090W, F115W, F150W, F200W, F277W, F356W, F410M and F444W) of wide/deep near-infrared imaging over an area of $\simeq 157$~arcmin$^2$ in the COSMOS survey region and $\simeq281$ arcmin$^2$ in the UDS survey region. The PRIMER MIRI dataset provides 2 bands (F770W and F1800W) of mid-infrared imaging covering $\simeq 121$ arcmin$^2$ in the COSMOS field and $\simeq 151$ arcmin$^2$ in the UDS field. The combined survey area with overlapping NIRCam+MIRI (i.e. 10-band {\it JWST}) imaging is $\simeq 230$ arcmin$^2$.
The data have been released at \url{https://archive.stsci.edu/prepds/primer/} with a common astrometric reference frame tied to Gaia DR3. We provide one image mosaic per filter with a resolution of 30\,mas per pixel for the NIRCam imaging and 60\,mas per pixel for the MIRI imaging. We also include matching (in dimensions and scale) re-reduced {\it HST} ACS/WFC and WFC3/UVIS/IR mosaics covering the areas of the PRIMER NIRCam imaging.
\end{abstract}

\vspace*{-1.5cm}

\keywords{galaxies: evolution --- galaxies: formation --- galaxies: high-redshift --- techniques: image processing}

\section{Introduction}

\label{sec:intro}

The \textit{JWST} Public Release IMaging for Extragalactic Research (PRIMER) program was designed to transform our understanding of galaxy and black-hole formation and evolution across cosmic time, extending observational constraints to the highest redshifts currently accessible. Executed early in the \textit{JWST} mission \citep{dunlop2021}, PRIMER was specifically structured to deliver large-area, deep near- and mid-infrared imaging capable of identifying statistically significant samples of high-redshift galaxies
and active galactic nuclei (AGN) beyond the reach of {\it HST} \citep[e.g.,][]{2013ApJ...763L...7E, McLeod2016, Oesch2018}, while simultaneously providing a legacy imaging data set suitable for spectroscopic follow up with \textit{JWST} \citep[e.g.,][]{2024Natur.628..277G, 2025ApJ...989L...7T, 2025MNRAS.540.2176C, 2026OJAp....956033N} and ground-based facilities such as the Atacama Large Millimeter Array (ALMA) \citep[e.g.,][]{2024A&A...691A.299G, 2026MNRAS.545f1961L}. The PRIMER program was executed by a large international collaboration designed to ensure optimal survey design, efficient execution, and rapid public delivery of science-ready data products to enable early community science and coordinated follow up observations.

The unique power of \textit{JWST} for studies of the early Universe arises primarily from its unprecedented sensitivity and angular resolution at wavelengths $\lambda \gtrsim 2\,\mu$m. These capabilities allow direct probing of the rest-frame optical emission of galaxies during the epoch of reionization and beyond, while simultaneously enabling measurements of stellar masses, dust attenuation, and star-formation histories. When imaging with the Near Infrared Camera \citep[NIRCam:][]{2005SPIE.5904....1R, 2023PASP..135b8001R} is combined with parallel mode observations using the Mid-Infrared Instrument \citep[MIRI:][]{2015PASP..127..584R, 2015PASP..127..595W}, deep imaging can be obtained across the extended wavelength range $0.9 < \lambda < 20\,\mu$m, providing continuous coverage from the near-to-mid infrared. PRIMER was designed to fully exploit this capability, delivering contiguous, fully-sampled NIRCam imaging over $\simeq 400$ arcmin$^2$, of which $\simeq 230$ arcmin$^2$ also received two-band MIRI imaging. Split between the two equatorial {\it HST} CANDELS legacy fields COSMOS and UDS \citep{2011ApJS..197...35G, 2011ApJS..197...36K}, the survey design mitigates cosmic variance while maximizing legacy value through overlap with extensive ancillary multi-wavelength data.

Relative to early \textit{JWST} imaging programs, PRIMER occupies a unique parameter space in survey area, wavelength coverage, and uniformity. Early Release Science (ERS: e.g., GLASS: \citealt{2022ApJ...935..110T}, CEERS: \citealt{2025ApJ...983L...4F}) and Guaranteed Time Observation (GTO: e.g., JADES: \citealt{2026ApJS..283....6E}) imaging programs provided critical early demonstrations of \textit{JWST} performance, but typically covered smaller contiguous areas and/or spanned more limited wavelength ranges. PRIMER instead delivers homogeneous multi-band NIRCam imaging over substantially larger contiguous regions, complemented by MIRI imaging which overlaps a large fraction of the NIRCam (and existing {\it HST}) survey areas. The resulting dataset provides an essential bridge between ultra-deep small-area {\it JWST} imaging (e.g., NGDEEP: \citealt{2024ApJ...965L...6B}, UNCOVER: \citealt{2024ApJ...974...92B}, MIDIS: \citealt{2025A&A...696A..57O}, GLIMPSE: \citealt{2025arXiv251107542A}, JADES Origins: \citealt{2025ApJS..281...50E}) and shallower wide-area surveys (e.g., COSMOS-Web: \citealt{2023ApJ...954...31C}) as well as pure-parallel programs covering large numbers of non-contiguous fields (such as PANORAMIC: \citealt{2025ApJ...979..140W}, and BEACON: \citealt{2025ApJ...983..152M}), enabling statistically robust multi-frequency studies of galaxy evolution across a wide range of redshifts, masses, and environments. With its unique combination of medium depth and moderate/large area, PRIMER is also, as planned, proving to be a powerful springboard for major NIRSpec spectroscopic surveys in subsequent {\it JWST} cycles (e.g., EXCELS: \citealt{2024MNRAS.534..325C}, CAPERS: \citealt{2024jwst.prop.6368D}, MoM: \citealt{2024jwst.prop.5224O}, RUBIES: \citealt{2025A&A...697A.189D}).

The primary scientific goals of PRIMER include (1) establishing the bright end of the galaxy luminosity function at $z \simeq 7$--$12$ \citep{2020MNRAS.493.2059B, 2023ApJ...948L..14C, 2024MNRAS.533.3222D, 2025ApJ...980..138H, 2026ApJ..1002..136W, McLeod2016}, (2) enabling robust stellar mass measurements for galaxies in the first billion years of cosmic history \citep{2021MNRAS.503.4413M, 2023ApJ...942L..27S, 2024MNRAS.533.1808W, 2026A&A...707A.391S}, (3) producing a complete census of dust-obscured star formation and AGN activity at intermediate redshift \citep{2024ApJ...968...38K, 2025ApJ...986..126K, 2025A&A...701A..30V, 2026MNRAS.545f1961L}, and (4) providing high resolution rest frame optical imaging of high redshift galaxies to enable morphological and spatially resolved spectral energy distribution analyses \citep{2024MNRAS.533.3724V, 2024MNRAS.534..325C, 2025ApJ...993..106C, 2025A&A...693A.313L, 2025ApJ...992...26L, 2025MNRAS.541..463H, 2026MNRAS.545f2087S, 2026MNRAS.550ag987M, 2026MNRAS.550g1180H, 2026arXiv260220247P}. Achieving these goals requires deep, homogeneous, fully sampled imaging that cannot be replicated through parallel observations obtained during spectroscopic programs alone.

In addition to its scientific goals, PRIMER was explicitly designed as a legacy imaging dataset requiring uniform, high-precision data processing. The scale of the NIRCam and MIRI data sets, comprising thousands of individual exposures across multiple filters and detectors, requires careful treatment of detector systematics, background structure, and correlated noise introduced during image resampling. While the \textit{JWST} calibration pipeline provides the fundamental detector-level corrections, survey scale imaging requires additional processing to ensure uniform astrometry, consistent background subtraction across large mosaics, and optimal combination of exposures with varying noise properties and coverage patterns.

For PRIMER, the NIRCam imaging was processed using the \pencil{} (\textbf{P}rimer \textbf{E}nhanced \textbf{N}IR\textbf{C}am \textbf{I}mage-processing \textbf{L}ibrary) NIRCam image reduction pipeline, which was specially developed for this program, and builds upon the standard \textit{JWST} calibration pipeline while incorporating survey-optimized processing steps for large-area extragalactic imaging. These include an improved treatment of detector artifacts such as $1/f$ noise and scattered light, refined background modeling designed to preserve low surface brightness structure while minimizing large-scale gradients, and resampling strategies optimized for stable point spread function (PSF) characterization and photometric uniformity. Particular emphasis was placed on producing data products that enable robust measurement of spatially-varying noise properties and depth variations, which are critical for the interpretation of faint source photometry and survey completeness. The resulting PRIMER NIRCam mosaics therefore provide not only a range of depth and area in the near-IR over these two fields, but also a uniform, well-characterized imaging data set suitable for precision photometric measurements, source detection, and statistical studies of galaxy populations across cosmic time. In this work, we focus on the processing and validation of the PRIMER NIRCam imaging data, including the characterization of photometric consistency, depth measurements, and spatial variations in sensitivity across the survey fields.

The PRIMER MIRI imaging data were processed using the Rainbow JWST Pipeline \citep{2023ApJ...951L...1P,2024ApJ...968....4P} which, following an approach similar to the NIRCam \pencil{} calibration, extends the procedures included in the official \textit{JWST} calibration pipeline to account for the peculiar behavior of the MIRI data. In particular, regular dark subtraction and flat-fielding for MIRI are not able to produce homogeneous background images, leaving significant large- and small-scale gradients across the detector. To account for this, and based on the experience gained by the MIRI European Consortium Team with laboratory and first on-flight datasets (see \citealt{2025A&A...696A..57O,2024ApJ...969L..10P}), as well as the expertise on the calibration of mid- and far-infrared detector data in the {\it Spitzer} (see, e.g., \citealt{2005PASP..117..503G}) and {\it Herschel} (see \citealt{2010A&A...518L..12E,2010A&A...518L..15P}) missions, a bespoke method was developed to filter the data by building background frames from the same observations being calibrated. In this work, we present the main aspects of the PRIMER MIRI data calibration and discuss on the effect of those bespoke procedures on the final depth of the mosaics. We remark that, in fact, the PRIMER MIRI datasets offered a magnificent benchmark to test the background homogenization algorithms, given the large amount of images taken in several epochs (making it possible to check for time dependent effects) with a homogeneous strategy in relatively low- to medium-background fields.

The layout of the remainder of the paper is as follows. First, in Section 2 we describe the design, layout, and execution of the PRIMER NIRCam and MIRI observations (including details of any problematic visits). In Section 3 we describe how the PRIMER NIRCam imaging was reduced using the new enhanced NIRCam data reduction pipeline, \pencil{},  Next, in Section 4 we provide the corresponding information for the MIRI imaging, describing how the PRIMER MIRI data were reduced and the final mosaics created using the Rainbow {\it JWST} pipeline (which was also in part developed specifically to ensure optimal reduction of the PRIMER data). Then, in Section 5 we provide an overview of the key characteristics of the PRIMER imaging, before providing a short summary of the technical details of the data release in Section 6. Finally, our main conclusions are summarized in Section 7.

\section{PRIMER Observations}
\label{sec:obs}

\subsection{PRIMER NIRCam observations}

Here we briefly discuss the \jwst{} NIRCam observations taken to create the \pds{} v1.0 dataset. In its current form the dataset includes two years of NIRCam observations taken from mid-2022 through mid-2024. This release only includes data from the PRIMER \jwst{} Cycle-1 program (PID 1837).

\begin{figure}[h]
    \centering
    \includegraphics[width=\linewidth]{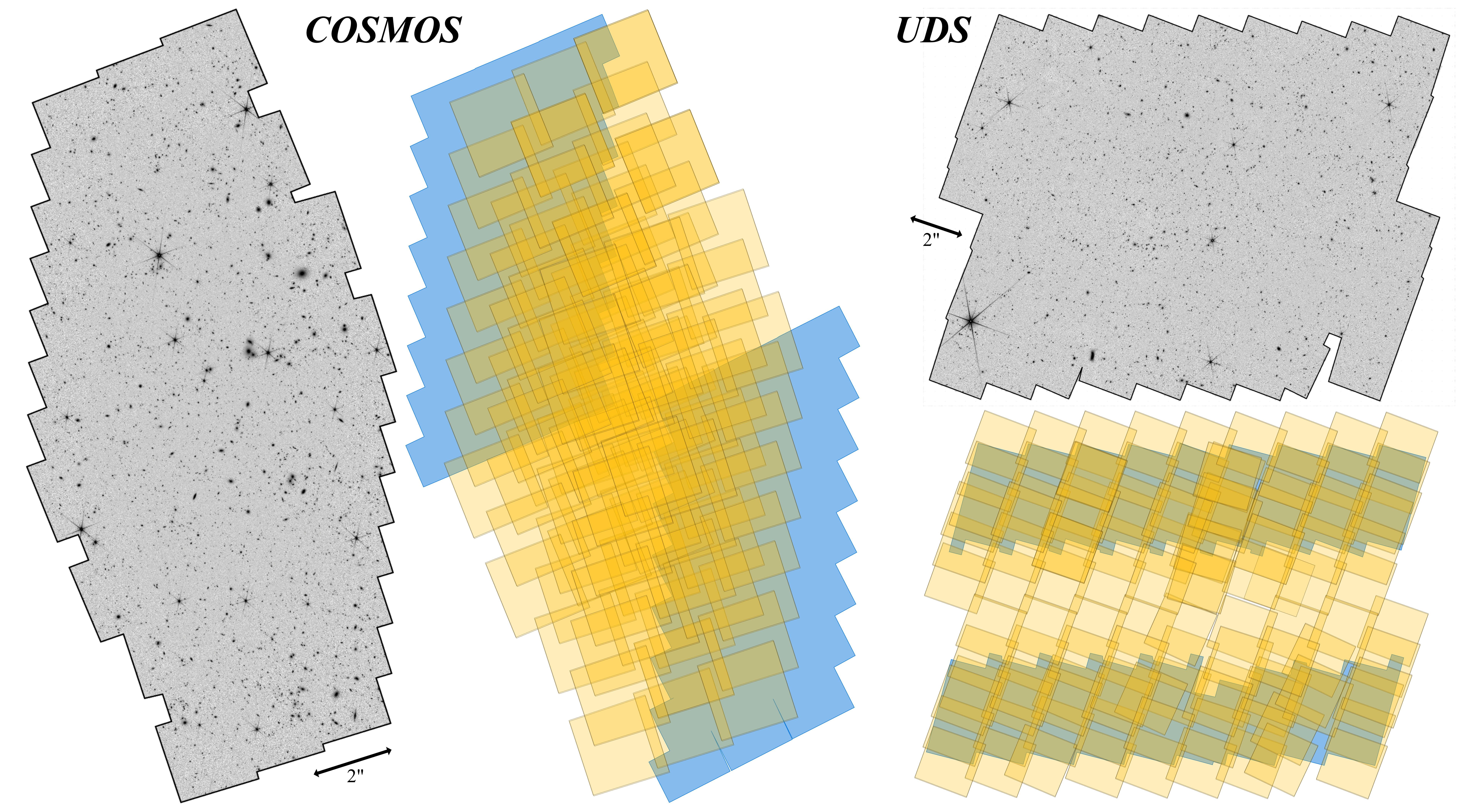}
    \caption{The PRIMER NIRCam imaging mosaics in the F277W filter. (left) The PRIMER COSMOS field showing the image mosaic on the left and the footprints of the individual NIRCam exposures on the right in yellow. (right) The image mosaic for the PRIMER UDS field is shown on the top and the exposure footprints of the bottom. The parallel MIRI footprints are shown in blue for each field.}
    \label{fig:footprint}
\end{figure}

The observing strategy used was focused on using NIRCam and MIRI instruments within the COSMOS and UDS CANDELS fields, and prioritized overlap with existing \hst{} imaging to enhance legacy value and facilitate ground-based follow-up. These equatorial CANDELS fields were selected for their accessibility from both hemispheres and the stability of {\it JWST} V3 position angle during observing windows. 
The PRIMER program is conceptually a NIRCam proposal that includes parallel MIRI imaging. However, due to the much smaller MIRI instantaneous field-of-view, and the desire for contiguous PRIMER MIRI mosaics, the observations were designed with MIRI as the primary {\it JWST} instrument with NIRCam as the parallel. The overlapping PRIMER NIRCam exposures impart stronger variation in the NIRCam mosaic exposure maps than is the case for the MIRI mosaics. The layout ensured sufficient depth to meet scientific goals, maximized the overlap between \jwst{} and \hst{} data, and balances NIRCam and MIRI coverage. The stepped and overlapping design of NIRCam pointings enhances the dynamic range of the survey (see Figure \ref{fig:footprint}).

The PRIMER \jwst{} Cycle-1 observing plan for the COSMOS and UDS fields was designed to take advantage of four available observing windows. Since these equatorial fields are observable only when \jwst{} is moving directly toward or away from them, the V3 position angle (PA) remains relatively stable within each window, maximizing observability while aiding in mosaic alignment. By utilizing two windows per field, the V3 PA rotates by approximately 180 degrees between visits, ensuring optimal overlap between NIRCam and MIRI mosaics. To optimize sub-pixel sampling for both instruments, we employed a coordinated parallel optimized dither pattern. Specifically, we selected the prime/parallel dither pattern \texttt{2-POINT-MIRI-F1800W-WITH-NIRCAM}, which ensured effective sub-pixel sampling of the NIRCam PSF.

%\vspace*{0.7in}

\begin{deluxetable}{lll}
\tablecaption{PRIMER NIRCam \& MIRI Imaging Summary\label{tab:summary}}
\tablewidth{0 pt}
\tablecolumns{3}
\tablehead{  & PRIMER COSMOS & PRIMER UDS  }
\startdata
Position (J2000)    & R.A. 10\hours~00\minutes~30\fs3, Dec. 02\arcdeg~19\arcmin~51\arcsec & R.A. 02\hours~18\minutes~28\fs5, Dec. --05\arcdeg~12\arcmin~03\arcsec \\
Exposure Dates      & Dec. 2022 to May 2024 & Jul. 2022 to Jul. 2024\\ 
\hline
\textbf{NIRCam} & & \\
\hline
Area & 157 arcmin$^2$ & 281 arcmin$^2$ \\
Image Size          & 26k$\times$44.1k at 0.03$\arcsec$/pixel & 41.8k$\times$32k at 0.03$\arcsec$/pixel \\
Filters & \multicolumn{2}{c}{F090W, F115W, F150W, F200W, F277W, F356W, F410M, F444W} \\
\hline
\textbf{MIRI} & & \\
\hline
Area & 120.9 arcmin$^2$ & 151.2 arcmin$^2$ \\
Image Size          & 12.4k$\times$20.4k at 0.06$\arcsec$/pixel & 16.2k$\times$18.2k at 0.06$\arcsec$/pixel \\
Filters & \multicolumn{2}{c}{F770W, F1800W} \\
\hline
Archive Link        & \multicolumn{2}{c}{\url{http://archive.stsci.edu/prepds/primer}} \\
\enddata
\end{deluxetable}

\vspace*{-1.0cm}

The central pointing positions, observing date ranges, area coverage, and filters used in the PRIMER NIRCam and MIRI imaging are summarized in Table 1. One of the reasons for the somewhat extended observing periods noted in Table 1 is that several PRIMER visits encountered observational issues, necessitating the submission of a WOPR (Webb Operations Problem Report) to facilitate a repeat visit. These issues varied from guide star or space network problems to scattered light artifacts. In several cases it was necessary to adjust the position and/or the orientation of the observations to correct the issue. The details of each repeated visit are provided in Table \ref{tab:issues}, with columns displaying the original observation and visit identifications, along with the repeated IDs and a description of the issue.

\begin{deluxetable*}{cccc}
\tablecaption{PRIMER Visits with Observational Issues \label{tab:issues}}
\tablecolumns{4}
\tablehead{
\colhead{Observation} & \colhead{Visit} & \colhead{Repeat (Obs:Visit)} & \colhead{Issue}
}
\startdata
\hline
\textbf{COSMOS} & & \\
\hline
4 & 19 & 30:1 & Deep Space Network issue. Only 50\% delivered to MAST. \\
4 & 20 & 29:1 & Guide Star problem. $\sim 20\arcsec$ offset North. \\
4 & 1 & 26:1 & Guide star acquisition issue. \\
4 & 7 & 28:1 & Guide star acquisition issue. \\
4 & 11 & 27:1 & Guide star acquisition issue. \\
3 & 21 & 36:1 & Strong scattered light artifacts. \\
3 & 22 & 37:1 & Strong scattered light artifacts. \\
3 & 23 & 38:1 & Strong scattered light artifacts. \\
3 & 24 & 39:1 & Strong scattered light artifacts. \\
\hline
\textbf{UDS} & & \\
\hline
14 & 1 & 31:1 & Strong scattered light streaking artifacts. \\
22 & 1 & 32:1 & Strong scattered light streaking artifacts. \\
23 & 1 & 33:1 & Strong scattered light streaking artifacts. \\
2 & 6 & 34:1 & Guide star acquisition issue. \\
2 & 8 & 35:1 & Guide star acquisition issue. \\
\enddata
\end{deluxetable*}

\vspace*{-1.0cm}

\subsection{PRIMER MIRI observations}

The two epochs planned for the PRIMER observations resulted in a compact NIRCam rectangular mosaic and two separated rectangles of MIRI data with the long side of those rectangles running on the North-South direction for COSMOS, and East-West for UDS (see Figure~\ref{fig:footprint}). Each one of the rectangles comprises a $8\times3$ MIRI image mosaic. The 24 pointings were observed twice with a 2-point dithering pattern (2-POINT-MIRI-F1800W-WITH-NIRCAM, i.e., using a nod of 1.7050\arcsec\, and  0.3850\arcsec\, in X and Y). Each dither with the F770W filter comprised 1 exposure of 1 integration with 160 groups in FASTR1 readout mode. For the F1800W filter, each dither comprised 1 exposure of 2 integrations with 80 groups again in FASTR1 readout mode. This strategy translates to two 888.013~s and two 893.563~s frames, for a total of 1776~s and 1787~s of integration per pixel for F770W and F1800W, respectively. The repetition of some observations means that 5 pointings in COSMOS and 3 pointings in UDS have an exposure time approximately double the nominal value.

\section{PRIMER NIRCam Image Reductions}
\label{sec:nircamreduc}

To process the more than 8,800 individual NIRCam images captured as part of the PRIMER program, we developed an image reduction pipeline called \pencil{} (\textbf{P}rimer \textbf{E}nhanced \textbf{N}IR\textbf{C}am \textbf{I}mage-processing \textbf{L}ibrary). Written in Python, the \pencil{} pipeline performs a series of processing tasks necessary to transform raw images into fully reduced, high quality science mosaics. While it is built on top of the standard \jwst{} Science Calibration Pipeline release v1.17.1 \citep{bushouse_2025_14597407}, \pencil{} offers several enhancements that were initially not included in the standard pipeline. It can be executed via a simple command line interface, allowing users to specify various arguments and options for each task. A short description of the processing tasks are shown Table \ref{tab:pencil_t}, while a more detailed discussion of each individual pipeline task is presented in the following sections.

%\newpage

\subsection{Pipeline Initialization}
\label{sec:init}
The \texttt{init} task initializes a pipeline run by importing individual NIRCam images from a dataset directory and organizing them into subdirectories based on their filters. Additionally, it can optionally generate a DS9 region file that outlines the footprints of individual images for each filter. It can also produce an output file containing a World Coordinate System (WCS) with the overall dimensions and scale that encompass all the input image footprints.

\begin{deluxetable*}{llc}
\tablecaption{\pencil{} Tasks \label{tab:pencil_t}}
\tablecolumns{3}
\tablehead{\colhead{Task} & \colhead{Description} & \colhead{Section}}
\startdata
\texttt{init} & Initalize a pipeline run for a dataset & \ref{sec:init} \\
\texttt{calib1} & Run Stage 1 of the \jwst{} calibration pipeline (ramp to slope) and mask snowballs & \ref{sec:calib1} \\
\texttt{calib2} & Run Stage 2 of the \jwst{} calibration pipeline (instrumental corrections) & \ref{sec:calib1} \\
\texttt{rmstripe} & Remove 1/f striping from calibrated images & \ref{sec:rmstripe} \\
\texttt{rmwisps} & Remove wisps from the calibrated images & \ref{sec:rmwisp} \\
\texttt{skysub} & Run skysub task or SkyMatchStep of the \jwst{} calibration pipeline on individual images  & \ref{sec:skysub} \\
\texttt{align} & Generate alignment catalogs and run TweakWCS on individual images& \ref{sec:align} \\
\texttt{mosaic} & Generate mosaic images for each filter in the dataset  & \ref{sec:mosaic} \\
\texttt{distrib} & Generate individual science, error, and weight images for each final mosaic/filter for distribution  & \ref{sec:mosaic}\\ 
\enddata
\end{deluxetable*}

\subsection{Detector Level Calibration}
\label{sec:calib1}
The \texttt{calib1} task takes as input the \texttt{uncal.fits} files. It runs the Stage 1 from the standard \jwst{} Science Calibration Pipeline which performs detector level to raw read ramps and includes corrections for dark current, flagging of known bad pixels, count rate non-linearity, jumps in the ramps produced by cosmic rays, and other effects. The task provides one additional option to improve detection of`Snowball' artifacts. All NIRCam detectors suffer from these large cosmic ray events which can affect hundreds of pixels in a circular pattern. While the standard \jwst{} Pipeline often flags the bright cores of the snowball artifacts, the diffuse outer regions generally remain in the output count rate images.

To better identify and remove these artifacts we incorporated software script developed by the CEERS ERS team called \texttt{snowball\_wrapper.py}. Briefly, the software detects snowballs as a contiguous region of flagged pixels in the GROUPDQ arrays of a NIRCam image. These detections are then classified into two tiers: large snowballs requiring broader masking and smaller ones needing less. Two median filters using tophat kernels at two different radii helps to distinguish the snowballs from smaller cosmic ray impacts. Then a two-stage binary dilation process expands the footprints, and the updated snowball mask is incorporated into the GROUPDQ array. The ramp fitting step then recalculates the flux in affected pixels by excluding cosmic ray jumps. See \citep[section 3.1.1]{2023ApJ...946L..12B} for a detailed discussion of the script.\footnote{We note that as of version v1.10.0, an (optional) improved Snowball detection step was added to the standard \jwst{} science calibration pipeline.}

\subsection{Instrument Level Calibration}
\subsubsection{Flat Fielding and Flux Calibration}
\label{sec:calib2}
The \texttt{calib2} task takes the \texttt{rate.fits} files as input and runs Stage 2 of the standard \jwst{} Science Calibration Pipeline, which performs instrument-level calibrations. This stage applies a simple mean background subtraction, updates the image WCS, flat-fields the science array using a flat-field reference image, and applies the photometric calibration, converting the pixel units from \emph{DN/s} to \emph{MJy/sr}. The calibration uses reference files retrieved from the \jwst{} Calibration Reference Data System (CRDS), specifically with the context file \texttt{jwst\_1322.pmap} for this data release.

\subsubsection{Removal of 1/f Noise}
\label{sec:rmstripe}
\jwst{}'s three near-infrared instruments all can suffer from artifacts due to \emph{1/f} correlated noise which causes vertical and horizontal striping patterns on individual images. The \pencil{} task \texttt{rmstripe} removes these striped patterns. There have been several scripts that are publicly available to remove these artifacts, we adopted to use the "image1overf" algorithm developed by Chris Willott\footnote{\url{https://github.com/chriswillott/jwst}} with some modifications. The algorithm first generates a bad pixel mask from the image data quality (DQ) array which is then combined with a source mask based on a $3\sigma$ clipped median of flux distribution of the background pixels. This mask is then used to generate a 2D background model using the Python \texttt{Photutils} \citep{larry_bradley_2025_14889440} library and this background model is subtracted from the image to separate background variations from \emph{1/f} stripe determination. A new mask is then generated from background subtracted image using the same median method but with tighter $2\sigma$ clipping. The horizontal striping is removed by computing the median value in each row while masking pixels and subtracting it from the image SCI array. 

For the vertical striping, we include an additional masking step to address a particular issue: when a column contains flux from a bright stellar source with a vertically oriented diffraction spike, the standard method can lead to an over subtraction in that column. This occurs because faint residual flux at the ends of the vertical diffraction spike remains unmasked when using the mask above, thus biasing the median column value with an increased level. In order to remove this bias we modify the mask by extending the vertical length masking in the columns affected by a large vertical diffraction spike.

\begin{figure}[h]
    \centering
    \includegraphics[width=\linewidth]{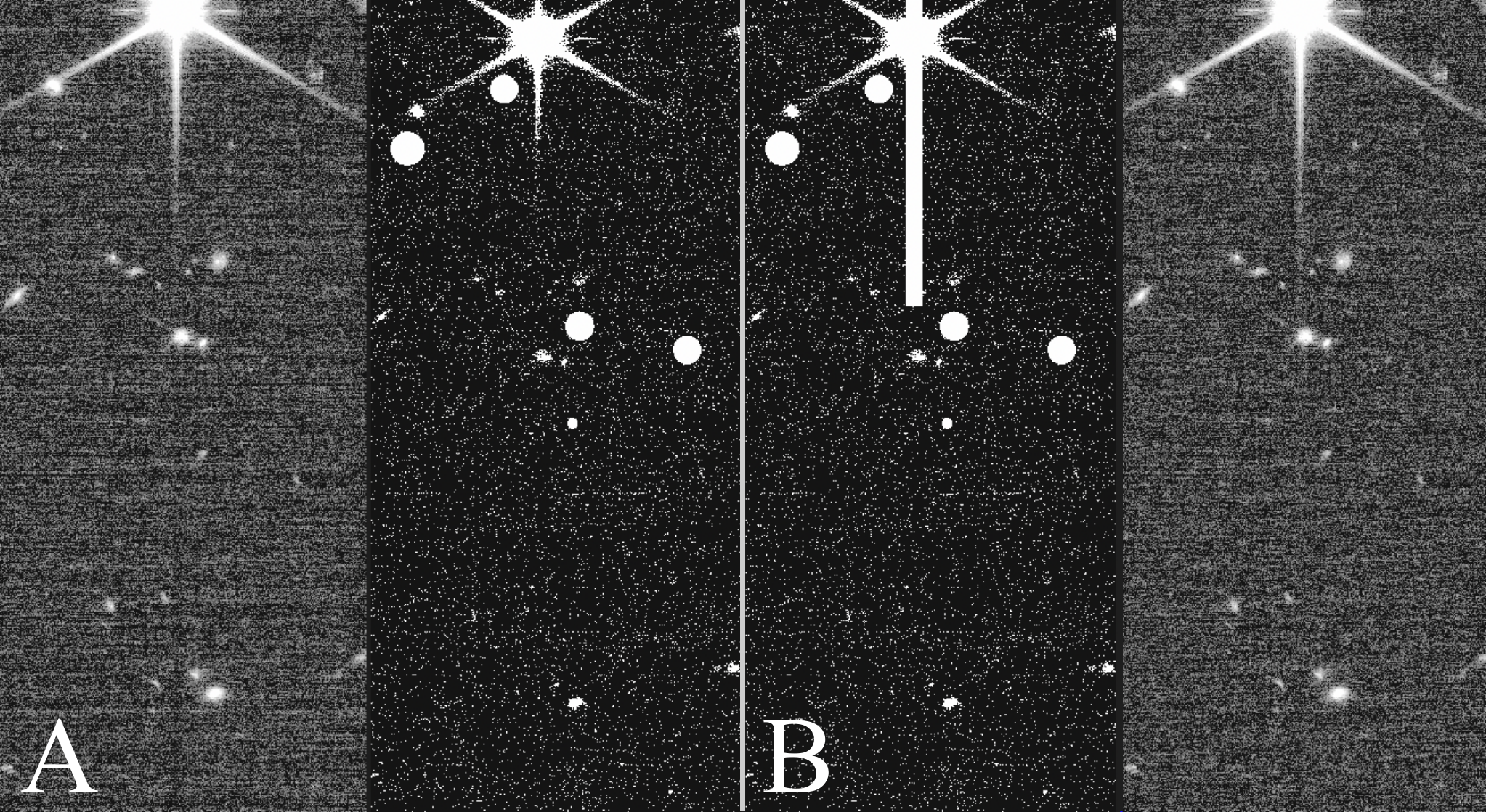}
    \caption{A) Shows a portion of an image with large diffraction spikes due to a bright stellar source where the \emph{1/f} over-subtraction in the vertical direction (\textit{left}) along with the corresponding mask (\textit{right}). B) The additional step where the masking of the vertical diffraction spike is extended (\textit{left}) is shown and the resulting image without the over-subtraction (\textit{right}).}
    \label{fig:rmstripe}
\end{figure}

Using the Python \texttt{scikit-image} library \citep{scikit-image}, we first generate a segmentation map of sources from the science image. We then apply the morphological function \texttt{remove\_small\_objects} to exclude all sources with an area smaller than 8000 or 4000 pixels (depending on the detector pixel scale). In the PRIMER dataset the brightest stellar sources are among the largest objects in each field. To identify these we perform a morphological binary dilation to expand their size and then label each source region using the \texttt{measure} function. Once labeled, we can use the region properties to determine the extent of the vertical diffraction spikes and extend their length to ensure that faint flux not captured in the initial masking iteration is included in the mask. See Figure \ref{fig:rmstripe}.

%\vspace*{0.3in}

\begin{figure}[h]
    \centering
    \includegraphics[width=\linewidth]{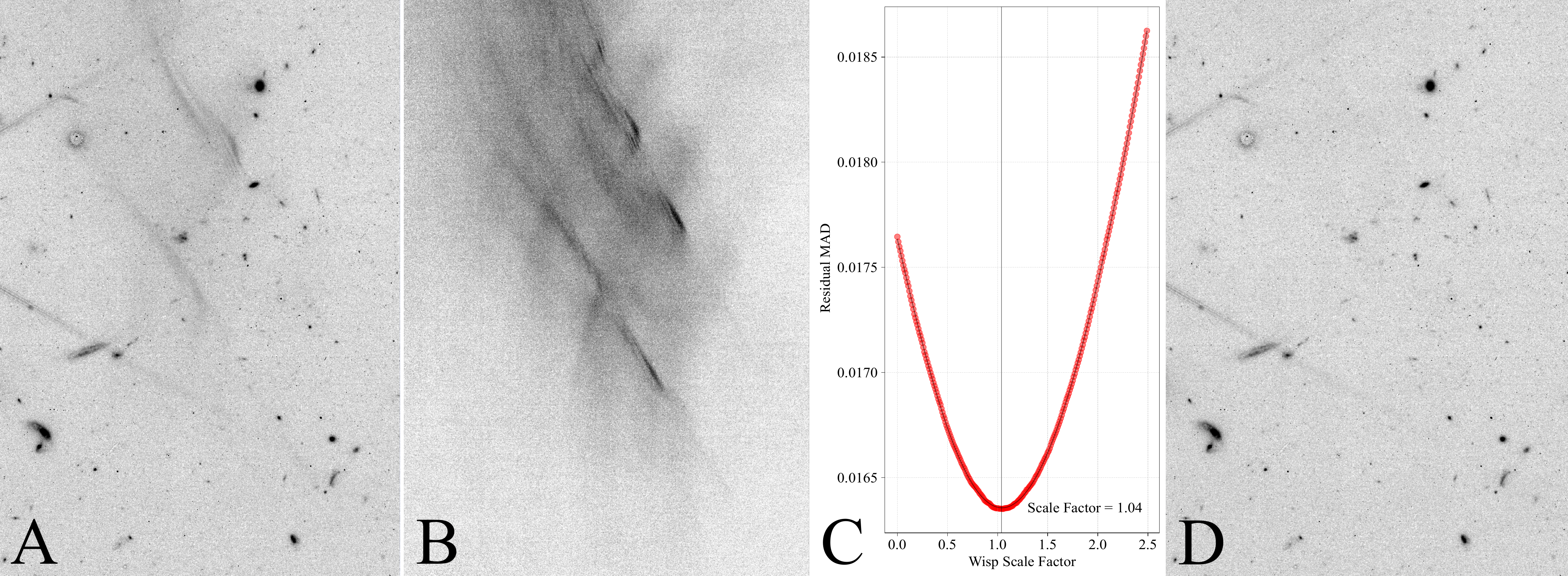}
    \caption{A) A portion of a B4 detector image with the $F200W$ filter affected by a wisp. B) The B4 $F200W$ median stacked wisp template. C) The derived template scaling factor (a value of 1.04 for this particular image). D) The final wisp subtracted image with the wisp artifact removed.}
    \label{fig:wisps}
\end{figure}

\subsubsection{Removal of Wisp Artifacts}
\label{sec:rmwisp} NIRCam observations are occasionally affected by optical features commonly referred to as wisps. Wisps arise from scattered off axis light from a secondary mirror strut, typically produced by bright stellar sources located just outside the instrument’s field of view. These features manifest as diffuse, low surface brightness structures that extend across portions of the detectors. Their morphology can include broad arcs, elongated streaks, or irregular veil like patterns whose appearance depends on the field orientation and the location of the off axis bright source.

The impact of wisps on science data is twofold. First, they contribute structured background emission, which can elevate the local noise and reduce the sensitivity to faint sources. Second, if sufficiently bright, wisps can bias source detection and photometry, particularly for low surface brightness galaxies or faint extended emission coincident with the affected regions. The amplitude and spatial distribution of wisps are detector dependent, varying from negligible to dominant, depending on the position of bright stellar sources relative to the detector footprint. These artifacts are most dominant on NIRCams's B4 detector, but fainter wisps can appear on the A3, A4, and B3 detectors as well.

The detector dependent wisp templates are constructed by first identifying exposures in which the wisp pattern is clearly visible. For each detector, the images are background subtracted and masked to remove sources and other artifacts, leaving only the large scale wisp pattern. These masked frames are then normalized and combined by median stacking maintaining only the wisp characteristic of a given  detector. The resulting image serves as the detector specific wisp template which can then be used for subsequent scaling and subtraction in the individual science exposures.

The \pencil{} task \texttt{rmwisps} is used to remove these additive artifacts. The \texttt{rmwisps} begins with the creation of a source mask using a segmentation map generated from the science image. Detected sources are expanded via morphological dilation to ensure that extended wings and diffraction spikes are excluded from the background estimation. 

A 2D background model is then constructed from the masked image using an iterative sigma-clipping algorithm (e.g., Background2D in \texttt{photutils}). The mesh size and filtering scale are selected to be significantly larger than the PSF FWHM, thereby preserving the broad spatial structures of the wisps while suppressing small scale noise. With a background subtracted image and sources masked, we then compute the scale factor between the science and template data\footnote{The wisp templates used were produced by Ben Sunnquist at STScI and are available at \url{https://stsci.box.com/s/1bymvf1lkrqbdn9rnkluzqk30e8o2bne}}. Using an array of scaling factors (0–2.5 in increments of 0.01) we multiply the template by the scaling factor and subtract and then the residuals are evaluated using the median absolute deviation (MAD) between the masked science data and the scaled template. The scale factor that minimizes the residual MAD is adopted. The scaled wisp template is then subtracted from the full science image, with negative values in the template set to zero to avoid over subtraction. The resulting frame preserves the scene while minimizing contamination from the wisp artifact as illustrated in Figure \ref{fig:wisps}.

\subsection{Individual Exposure Processing}
\subsubsection{Sky Subtraction}
\label{sec:skysub}
Because the PRIMER images primarily contain relatively small objects and stellar sources, with more than 87\% of the pixels representing background, we chose to perform background subtraction on each individual image. The \pencil{} task \texttt{skysub} is used to perform the background subtraction in each individual image.

The process begins with an initial background estimate on the unmasked input image using the \texttt{photutils Background2D} function. This first pass employs a large 128 pixel mesh, a $1.5\sigma$ clipping threshold, and excludes the brightest 10\% of pixels to reduce source bias. The background is calculated using the \texttt{BiweightLocationBackground} estimator, which is robust against outliers, and interpolated across meshes with the \texttt{BkgZoomInterpolator} for smooth tiling. The resulting background model is subtracted from the image, and the residuals are used to create a preliminary mask that flags pixels exceeding $1.5\sigma$ above the local background RMS.

A second pass with \texttt{Background2D} is then applied to the original image, this time using a finer 16 pixel mesh and a $3\sigma$ clipping threshold. This step generates an additional mask that better captures the extended wings around bright sources. The two masks are combined, after which two \texttt{scikit-image} morphology operations are applied: small holes in the mask are filled, and a binary dilation with a disk kernel is performed to expand the masked regions. Pixels flagged in the image’s data quality (DQ) array are added to this combined mask to form the final mask.

Finally, \texttt{Background2D} is run once more on the input image using the final mask and a 16 pixel mesh. The resulting background model is subtracted from the original image to produce the sky subtracted science frame.

\vspace*{0.1in}

\subsection{Image Alignment}
\subsubsection{Astrometric Catalog Generation}
In order to acquire precise registration across all of the images used in the dataset we first had to develop an astrometric-ally correct catalog of sources that can be used align images over the entire area covered by the two PRIMER fields. While there exist several ground-based catalogs that cover both fields, we were unable, even after numerous iterations, to precisely register all images at the resolution required for \jwst{} imaging. The main issues here are the large differences in the PSF and the fact that many of the point sources which would normally be used for registration have changed position on the celestial sphere due to proper motion. Also, generally there are too few Gaia DR3 sources covering each field to achieve reliable individual image alignment.

Given these issues, we produced astrometric catalogs based on ACS/WFC F814W data from previous \hst{} programs. For both fields we began by first reprocessing and creating a mosaic image from the CANDELS COSMOS and UDS (\hst{} Program IDs 12440 \& 12064) individual image exposures downloaded from the MAST archive. First, we used the original CANDELS v1.0 mosaics and created catalogs using the Python \texttt{SEP} package \citep{Barbary2016} (this package provides a Python interface to Source Extractor \citep{1996A&AS..117..393B}). We then matched the catalogs to Gaia sources covering each field and used the Python \texttt{TweakWCS}\footnote{\url{https://github.com/spacetelescope/tweakwcs}} package to fit the matched sources and determine a global offset and rotation for each field. These offsets were then applied to the catalog generated above, giving us a new catalog which has been registered to Gaia and is then used for aligning individual images. We then created new F814W mosaics (with the latest calibrated images downloaded from MAST) using the \hlfred{}\footnote{\url{https://github.com/dkmagee/hlfred}} pipeline and an initial astrometric catalog from these new mosaics.

This initial astrometric catalog only covers the central area of the full PRIMER NIRCam mosaics, particularly in the UDS field. In order to generate a catalog that covers the full footprint of each field we use an iterative process in which we bootstrap a global astrometric catalog using the following procedure:
\begin{enumerate}
  \item Find images that only overlap the outer edges of the previous iteration mosaic (the first iteration uses our initial reduction mosaics as discussed above).
  \item Align the overlapping images and generate a new mosaic of the overlapping images using \hlfred{} and create a catalog.
  \item Check astrometry of overlapping regions by visually inspecting an overlay of the previous iteration catalog and by inspecting $dx, dy$ plots.
  \item Combine the previous iteration mosaic with the new overlap mosaics and create a new expanded astrometric catalog for the next iteration.
\end{enumerate}

Before proceeding to the next iteration we check the global residuals for sources in the overlapping areas covering the previous and the new overlapping mosaics. These residuals were found to be below $\leq 15 mas$ for each iteration. 

With the COSMOS field we only needed to perform a single iteration to generate the F814W mosaic, adding two pointings from the original COSMOS \hst{} Treasury program (\hst{} Program ID 9822), thus providing full coverage of the PRIMER COSMOS NIRCam imaging footprint. From this mosaic we generate an astrometric catalog and use it to align the PRIMER COSMOS NIRCam F277W imaging. We then create a final astrometric reference catalog from the F277W mosaic and this catalog is used to align all images in the seven other filters.

\begin{figure}[h]
    \centering
    \includegraphics[width=\linewidth]{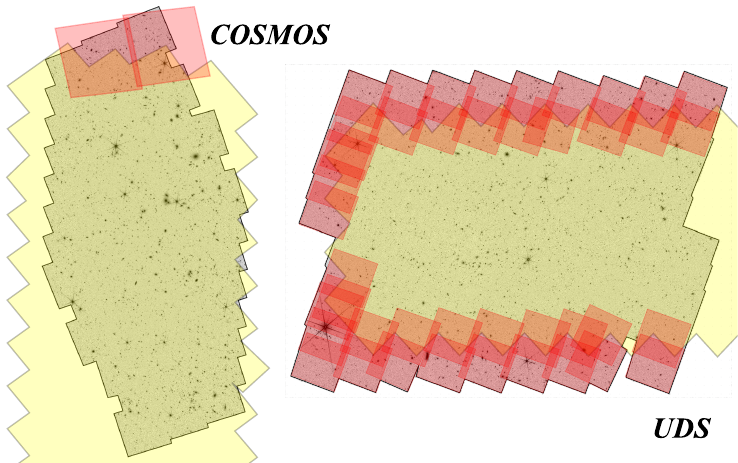}
    \caption{The PRIMER COSMOS and UDS F277W mosaics are displayed with the CANDELS ACS/WFC F814W overlapping footprints shown in yellow. For the COSMOS field we include two overlapping observations from the original COSMOS ACS/WFC dataset (shown in red) to provide complete coverage over the PRIMER COSMOS footprint. For the UDS there are only a few scattered ACS/WFC observations outside the CANDELS footprint, providing insufficient additional coverage over the PRIMER UDS NIRCam footprint. The first iteration using our CANDELS F814W catalog for aligning the NIRCam imaging is shown in orange while the second iteration is shown in red. The result is an astrometric reference catalog with full coverage across the PRIMER UDS footprint.}
    \label{fig:overlap}
\end{figure}

In the UDS field there are only a few pointings of \hst{} imaging beyond the original CANDELS ACS data. Initially we generated a hybrid catalog composed of sources from our CANDELS UDS F814W mosaic and then, for the area not covered by the F814W imaging, we used ground-based $J$-band imaging from the UKIDSS UDS Survey DR11 \citep{2008MNRAS.384..637H}. This hybrid catalog was used for alignment of our early reductions of the mosaics. Once all the PRIMER UDS NIRCam observations were completed we generated a new astrometric catalog utilizing the PRIMER UDS F277W data itself. Using the same bootstrapping procedure discussed above, we begin by identifying all PRIMER UDS NIRCam F277W images that overlap the footprint of the ACS/WFC F814W UDS mosaic with at least 40 percent coverage. These images are aligned using the F814W UDS catalog and we then generate a first iteration F277W mosaic and catalog. This process is repeated once more in a second iteration, and to create a final astrometric catalog across the full PRIMER UDS footprint (see Figure \ref{fig:overlap}). In generating these two catalogs we used a $3\sigma$ detection threshold and the ratio of the semi-major and semi-minor axes computed by \texttt{SEP} within a range of 0.5 to 1.5 to avoid selecting elongated objects as alignment sources. With these selection parameters we are able to generate catalogs with a large number of alignment sources which is beneficial for the alignment task in \pencil{}.

\vspace*{0.5cm}

\subsubsection{Overall Alignment}
\label{sec:align}
The overall alignment is  performed using the \pencil{} task \texttt{align} which provides several options when aligning images. These include options for providing an external reference catalog, creating custom catalogs for each individual image, aligning each image individually and options to set various parameters such as search radius, detection threshold and the minimum number of objects allowed for fitting. When using the \texttt{align} task with the default parameters the standard pipeline's \texttt{TweakReg} step is used to align the input images.

\texttt{TweakReg} begins by first detecting compact sources in each input image using an N-sigma threshold and shape constraints. The pixel positions of these sources are then transformed into initial sky coordinates using the original image WCS. It then matches the detected sources either internally by cross matching between overlapping JWST exposures or externally by matching to an absolute astrometric reference catalog if one is provided. A robust matching algorithm and outlier rejection are applied to remove spurious detections and mismatches. From the matched source catalogs, \texttt{TweakReg} determines a corrective transformation and applies it to the WCS using a least squares minimization to reduce residual offsets between matched sources. The WCS updates are then written back into the image metadata resulting in a consistent astrometric frame with improved relative and absolute alignment when an external reference catalog is used.

For aligning the PRIMER dataset we developed a slightly different approach using the Python \texttt{TweakWCS}\footnote{\url{https://github.com/spacetelescope/tweakwcs}} package (which \texttt{TweakReg} step is built upon). The \texttt{align} task has an option to align each image individually when given an external reference catalog\footnote{We would like to note that this capability has been implemented in the \jwst{} standard pipeline since v1.12.5.}. When the align individual option is set in \texttt{align} a catalog is generated for each image using \texttt{SEP} which, at the time of development, provided greater control over various source selection parameters. 

When the individual option is used, the \texttt{align} task begins by generating the catalog for each input image. Generally, a detection threshold in the range 5-10$\sigma$ is used to detect brighter alignment sources in the image. However, for the PRIMER dataset we chose to use a 3$\sigma$ detection threshold. Using this lower threshold for single images ensures that a sufficient number of sources are selected for use as alignment sources given that the depth of the F277W image used for generating the alignment reference catalog is much deeper than an individual exposure. This is particularly helpful in aligning the images taken in the short-wavelength filters since the image is roughly one quarter the area of a single long-wavelength image.

After the individual source catalogs have been generated, they are passed to the \texttt{align\_wcs} function in \texttt{TweakWCS}. This routine determines and applies corrections to the WCS of each image by placing them onto a common astrometric reference frame. The alignment is obtained by matching the detected sources in each exposure to an external reference catalog and solving for the transformation offset and rotation parameters which minimize the positional residuals. The resulting best-fitting transformation is then written to the WCS metadata of the input image.

\begin{figure}[h]
    \centering
    \includegraphics[width=\textwidth, height=0.9\textheight, keepaspectratio]{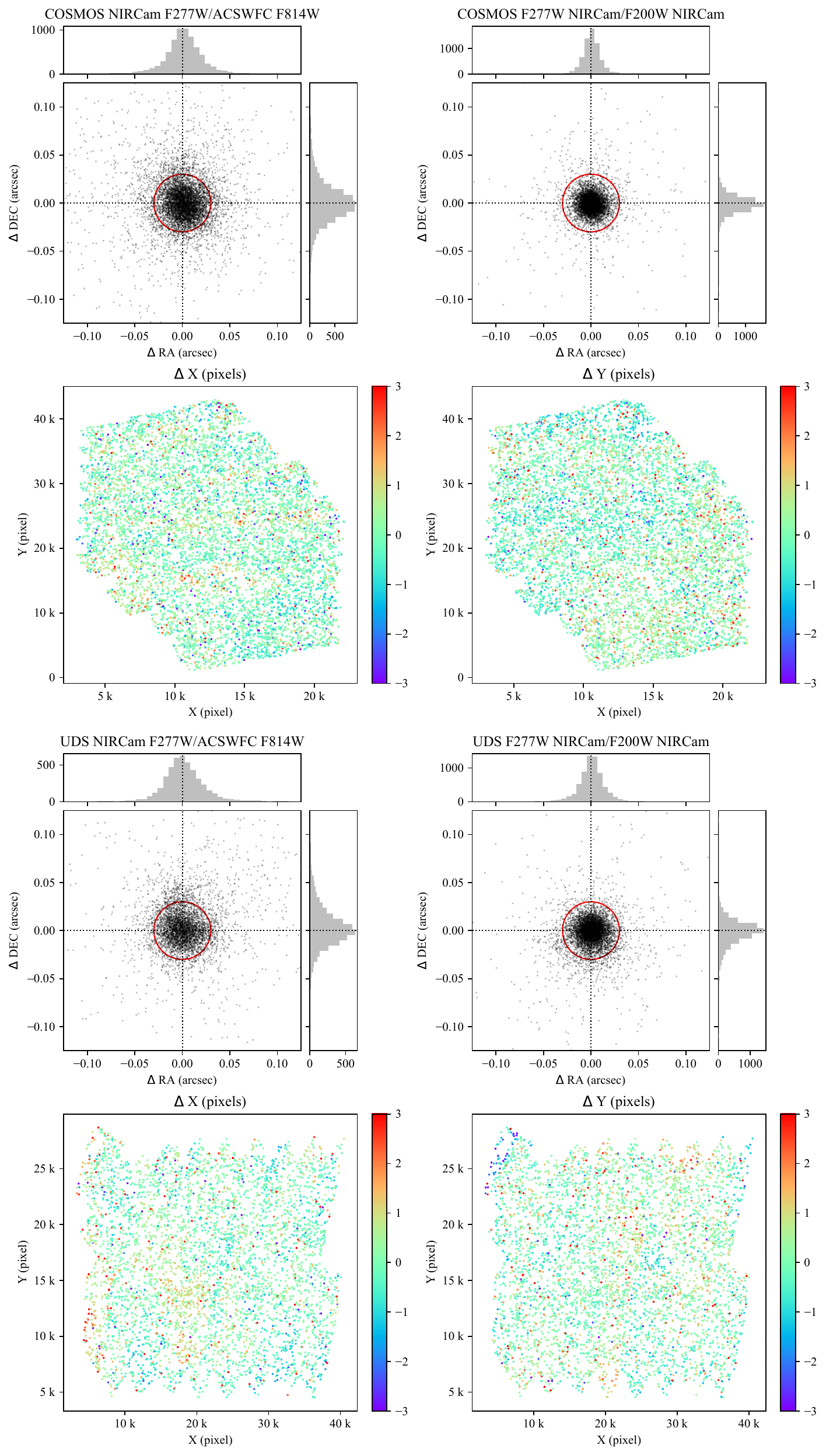}
    \caption{Astrometric alignment characteristics for the PRIMER COSMOS (upper row) and PRIMER UDS (lower row) fields. The left-hand panels show the $\Delta$RA and $\Delta$DEC offsets for sources cross-matched between the initial NIRCam F277W images and the ACS/WFC F814W imaging, while the right-hand panels show the corresponding offsets between NIRCam F277W and NIRCam F200W. In both comparisons, the median offsets in $\Delta$RA and $\Delta$DEC are centered near zero. For brevity, only the F277W–F200W NIRCam comparison is shown. However, the remaining seven filters in the dataset exhibit similarly consistent behavior. The central panels show the corresponding 2D $\Delta$X–$\Delta$Y distributions, where color encodes the magnitude of the offsets. The majority of matched sources lie within $ < 1$ pixel (turquoise), while the larger outliers (orange/red and blue/purple) generally correspond to extended sources that are rejected during the astrometric alignment fitting process.}
    \label{fig:alignment}
\end{figure}

For the PRIMER dataset, a search radius of 5$\arcsec$ was sufficient to achieve robust matches, with the exception of exposures from Observation 4, Visit 20 in the COSMOS field, for which the radius was increased to 20$\arcsec$ to compensate for an incorrect initial WCS (caused by a guide star issue). Upon completion of the absolute alignment against our derived reference catalogs, the updated WCS solutions provided a consistent astrometric frame for subsequent image combination and mosaic generation. In Figure \ref{fig:alignment} we illustrate the overall quality of the image alignment in both the PRIMER COSMOS and PRIMER UDS fields by comparing the initial F277W alignments against the ACS/WFC F814W image astrometry, and then comparing of the alignment of the F200W and F277W NIRCam imaging. The $rms$ for the initial F277W/F814W alignment is $\sim$18\,mas for both fields, while the $rms$ for the F200W/F277W (and all other NIRCam filters) varies from $\sim$5-15\,mas with LW filters on the lower side of the $rms$ range and SW filters on the higher end (due to variations in the PSF across the filter range).

\newpage

\subsection{Mosaic Generation}
\label{sec:mosaic}
The final step of the reduction process is generating the full mosaic imaging for both fields. This is performed using the \pencil{} task \texttt{mosaic} which is built on the \jwst{} standard pipeline Stage 3 routine \texttt{calwebb\_image3}. The \texttt{calwebb\_image3} pipeline performs the final stage of \jwst{} imaging calibration for datasets composed of multiple exposures. Its primary function is to produce combined, astrometrically aligned, photometrically calibrated science mosaics and their associated products from the individually calibrated exposures generated by Stage 2 (\texttt{calwebb\_image2}). The pipeline operates on groups of exposures that share a common instrument configuration and filter, but which may differ in dither position or visit.

\texttt{calwebb\_image3} executes a sequence of steps that include: (i) background matching and subtraction to ensure consistent sky levels between exposures, (ii) astrometric refinement through the \texttt{TweakReg} step, which aligns the WCS solutions into a common reference frame, (iii) resampling and image combination via the \texttt{Resample} step using the drizzle algorithm \citep{Fruchter_2002} to interpolate individual exposures onto a common output grid while performing outlier detection to flag cosmic rays and other detector artifacts, and (iv) optional source detection and catalog construction with the \texttt{SourceCatalog} step. The resulting outputs include the combined science mosaic, corresponding weight and context maps, and a source catalog giving the positions, morphologies, and photometry for the detected objects. In combination, these operations transform the calibrated detector-level images into the final science-ready mosaics.

In the \texttt{mosaic} task we perform only the resampling and outlier detection steps of \texttt{calwebb\_image3}, as sky subtraction and astrometric alignment have already been applied to the input images. This task also provides capabilities not available in the standard \jwst{} pipeline, including the option to supply a reference image whose WCS the output mosaic will match, and the ability to generate very large mosaics using hundreds of images. When a reference image is provided, the mosaic produced by \texttt{mosaic} adopts the reference image’s dimensions, pixel scale, rotation, and WCS parameters (specifically the \texttt{CRPIX} and \texttt{CRVAL} keywords). This functionality is useful for matching imaging from other datasets or programs, whether from \jwst{}, \hst{}, or other observatories.

For the PRIMER NIRCam dataset, we developed an option within the \texttt{mosaic} task that enables the construction of mosaics from a very large number of input images spanning wide areas. This option allows the dataset to be partitioned into an $n\times n$ grid, with each grid cell processed independently. By operating on smaller subsets of the data, the memory requirements are substantially reduced compared to processing all exposures for a given filter simultaneously. With the COSMOS field we used a $4\times 9$ grid for the SW data and a $2\times 9$ grid for the LW data. For the UDS field we used a $4\times 16$ grid for the SW data and a $2\times 9$ grid for the LW data. For both fields all the individual SW and LW filter mosaics were resampled to a scale of 0.03$\arcsec$/pixel using a drizzle \texttt{pixfrac} of 0.75.

The final \pencil{} task executed after the \texttt{mosaic} step is the \texttt{distrib} task. This task extracts the science, error, and weight extensions from the \texttt{\_i2d.fits} images produced by the standard pipeline’s resample step and generates separate mosaics for each, facilitating distribution as individual mosaic products. It can also (optionally) stitch the individual grid cell mosaics back together to produce the full size mosaics, and (optionally) build a source catalog from the science mosaic to serve as an external reference catalog for aligning other filters within the dataset.

%\newpage
\vspace*{0.5cm}

\section{PRIMER MIRI Image Reductions}
\label{sec:mirireduc}

The MIRI data were reduced with the Rainbow {\it JWST} pipeline written in c++ \citep[][see also \citealt{2024ApJ...976..224A,2025A&A...696A..57O}]{2023ApJ...951L...1P,2024ApJ...968....4P}, many of whose steps were in fact developed using the PRIMER data. The Rainbow pipeline uses the official {\it JWST} pipeline as the base, adding several offline bespoke procedures especially created to improve the quality (mainly in terms of depth and astrometry) of the final MIRI mosaics with an iterative method. In this paper, we present reductions based on Rainbow database version v1.8, using {\it JWST} version v2.0.1, jwst\_1535.pmap. 

The {\it JWST} pipeline flow starts with a default execution of the standard {\it JWST} packages including stage~1 of the {\it JWST} package (ramp fit), stage~2 (calibration) and stage~3 (mosaicking). The first mosaic obtained for the MIRI dataset is then passed through the Rainbow software to detect sources and construct a segmentation map with SExtractor \citep{1996A&AS..117..393B}. Given the strong gradients and artifacts present in the background of the MIRI mosaics directly obtained with the {\sc jwst} default pipeline, the SExtractor execution is run with a high detection threshold, only detecting the brightest sources. The segmentation maps are passed through a dilation algorithm (using the OpenCV python package) with a 5-pixel width.

The segmentation maps are used to mask sources in the images resulting from applying stage~2 of the {\it JWST} pipeline, which have extension {\it cal.fits}. The background of the cal files (which include strong effects in rows and columns, apart from a general gradient, mainly in the Y direction) is then subtracted by median filtering the frames in the X and Y directions, and also in 64-pixel chunks in the Y-direction. The new cal files are then mosaicked again (running stage~3 of the {\it JWST} pipeline) and a new segmentation map is constructed with SExtractor, this time allowing the detection of fainter sources. 

The final correction in the cal.fits images is obtained with what we call the super-background step. This method is already outlined in \citet{2024ApJ...976..224A}, and used in \citet{2024ApJ...968....4P} and \citet[][in this case, with a python reimplementation]{2023ApJ...951L...1P}. Here we provide a detailed description of the step. For each cal.fits image, we construct a super-background frame by calculating the median of all other cal files taken within 3 months of the observation date of the frame we want to correct, after masking the sources with the segmentation map constructed before. The number of images entering the super-background frame for the COSMOS field varies from 61 to 95 for most of the dataset, being reduced to 15-27 for the repeated observations. For the UDS MIRI imaging, the number of frames is 104-110 for the regular observations, and 7 for the repeated visits.

\begin{figure}[h]
    \centering
    \includegraphics[width=\textwidth, height=0.9\textheight, keepaspectratio]{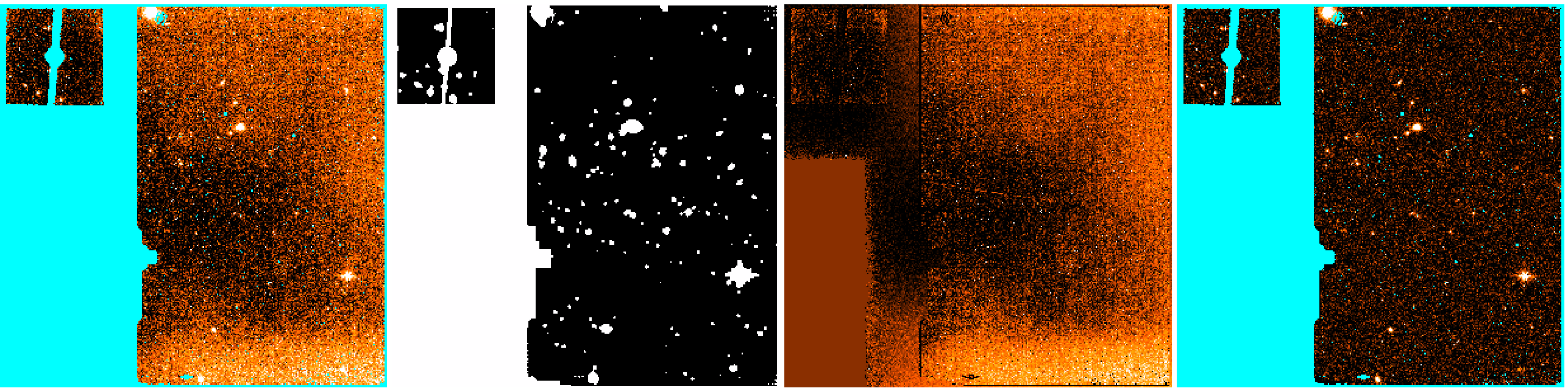}
    \caption{Super-background correction for one of the F770W frames in the PRIMER COSMOS imaging. On the left, we show the cal.fits file (i.e., completely calibrated image), with a linear color scale and cuts at 9.2 and 9.5~MJy/sr. Cyan pixels are NaNs. The second panel shows the mask, with sources indicated in white (as well as bad pixels or unusable pixels). In the center right panel, the super-background frame is depicted, using the same cuts. On the right, the final cal.fits file after super-background subtraction is shown, with cuts at 0 to 0.3~MJy/sr.}
    \label{fig:miri_full}
\end{figure}

The super-background procedure is illustrated in Figure~\ref{fig:miri_full}. The clear structure seen in calibrated MIRI frames at the few percent level is largely corrected by our procedure. In addition, the rms is decreased from 0.07 to 0.04 MJy/sr.

The new cal files are then mosaicked together. The new mosaic is used to construct the final source mask, and then we recalculate the super-background frames and mosaic one final time. The final mosaic has a pixel scale of 60 mas. This value is roughly half of the original pixel size, a similar ratio compared to the resampling carried out for the NIRCam (LW) data, and allows a direct comparison between NIRCam and MIRI after applying a $2\times2$ binning to the NIRCam images.

\begin{figure}[h]
    \centering
    \includegraphics[width=\textwidth, height=0.25\textheight, keepaspectratio,angle=-90]{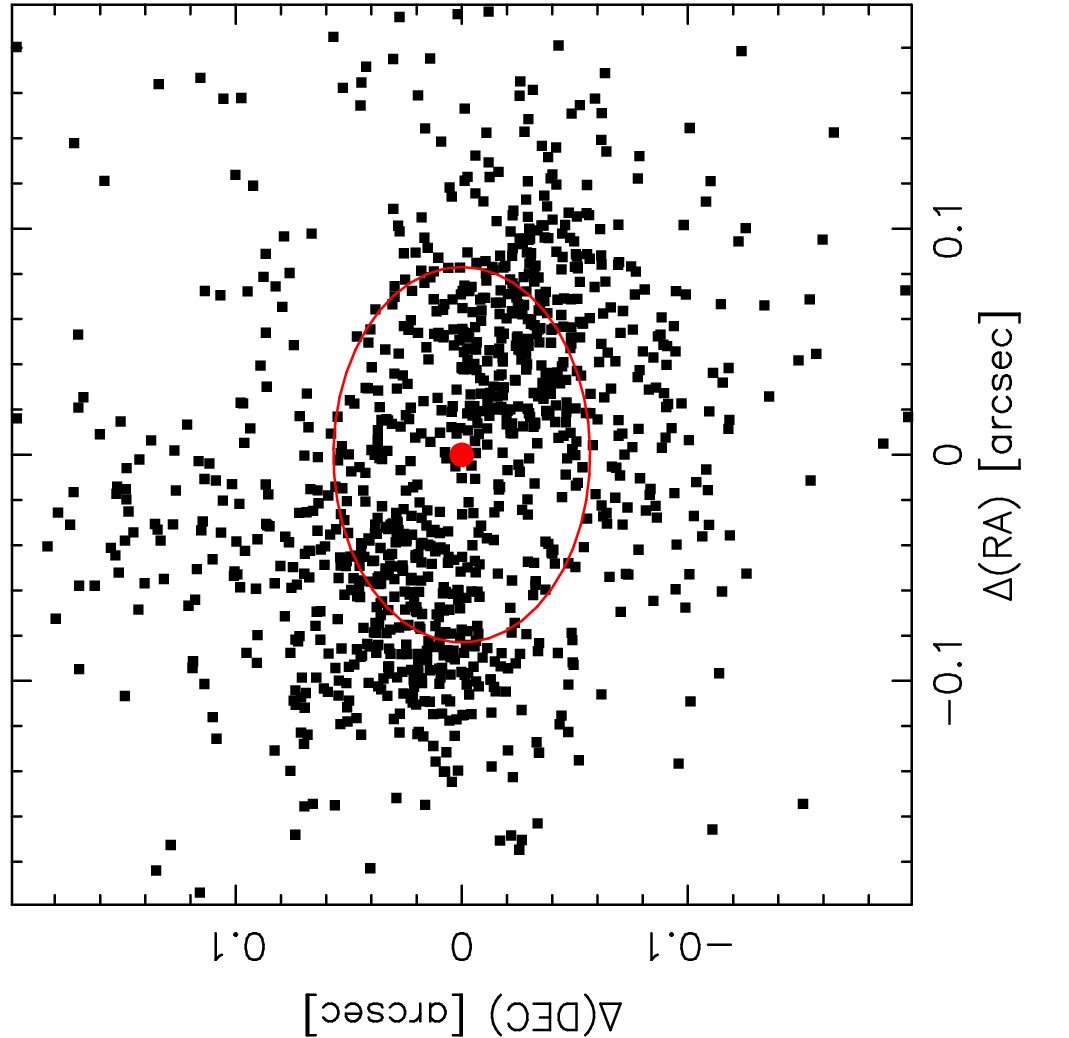}
    \includegraphics[width=\textwidth, height=0.25\textheight, keepaspectratio,angle=-90]{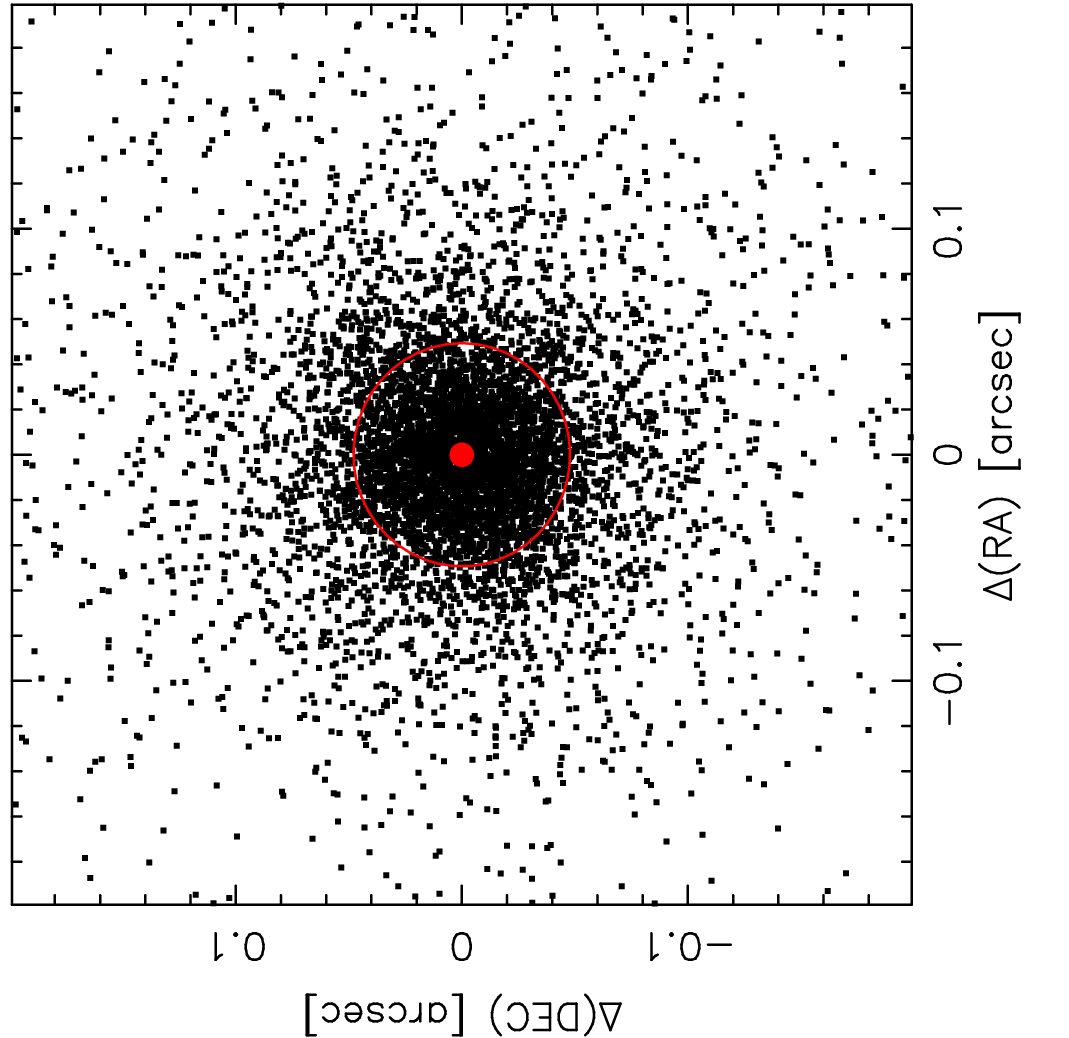}
    \includegraphics[width=\textwidth, height=0.25\textheight, keepaspectratio,angle=-90]{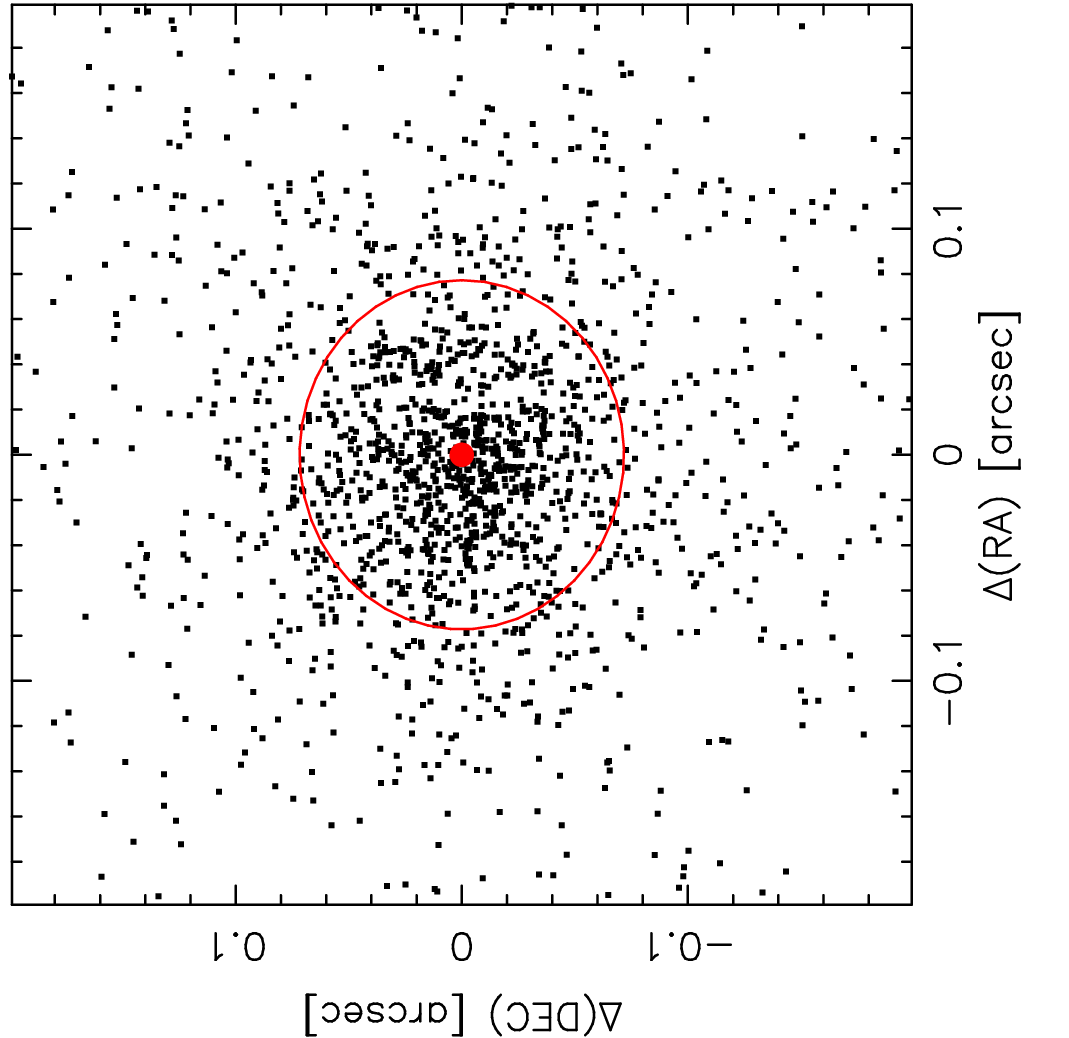}
    \caption{WCS solutions for the MIRI data in the PRIMER COSMOS field (similar results are obtained for the UDS). {\it Left:} Solution for the F770W mosaic obtained by the {\it JWST} pipeline using an external catalog built with F814W HST/ACS sources. The coordinates of the input catalog are compared with the coordinates of the centroids measured in the final mosaic. {\it Middle:} Solution obtained by the Rainbow pipeline with the \texttt{TweakReg} package released by the CEERS Team \citet{2023ApJ...946L..12B}. {\it Right:} Final results for MIRI F1800W, using the same bespoke procedure, but with the reference catalog being based on the F770W mosaic.}
    \label{fig:miri_wcs}
\end{figure}

The WCS solutions for the final MIRI F770W mosaics were based on the F814W ACS catalogs used for the NIRCam reduction. The F1800W WCS was then referenced to a catalog of F770W sources. Before calibrating the WCS of the whole dataset, for observation 20 in COSMOS, we manually edited the CRVAL[1,2] and [RA,DEC]\_REF header keywords to account for the 20\arcsec\, offset, after realizing that the pipeline could not deal with such a large WCS offset. In addition, using the \texttt{TweakReg} package built-in in the {\it JWST} software, we were not able to obtain a homogeneous WCS solution for any mosaic: there were distortions at the 0.2\arcsec\, level in right ascension and 0.1\arcsec\, in declination. To solve this issue, the Rainbow pipeline calibrates the WCS of the cal files (i.e., the stage2 output) using the modified \texttt{TweakReg} package released by the CEERS Team \citep{2023ApJ...946L..12B}, and then runs stage3 of the {\sc jwst} pipeline with its \texttt{TweakReg} step switched off. With this bespoke step implemented in our pipeline, we managed to obtain a uniform WCS solution with an rms of 0.04\arcsec\, for F770W and 0.07\arcsec\, for F1800W (see Figure~\ref{fig:miri_wcs}). We note that the pixel size of the MIRI detector is 0.11\arcsec\, on a side, and the FWHM delivered by the F770W and F1800W imaging is 0.3\arcsec\, and 0.6\arcsec, respectively, so the WCS rms is around half a pixel, and a factor of $\simeq 3$ smaller than the PSF (standard deviation).

A final bespoke procedure was introduced to calibrate the PRIMER MIRI data and produce a single mosaic per band. Especially in COSMOS, and given our efforts to merge our dataset with those from other programs (e.g., COSMOS-Web, \citealt{2023ApJ...954...31C}), for example for the F770W band, we had to work with tiles when rerunning stage 3 of the pipeline, and then merge them offline. The procedure and properties of the final MIRI mosaics combining PRIMER with other public MIRI datasets will be described in a future paper (P\'erez-Gonz\'alez et al., in prep.). 

%\vspace*{0.3in}

\section{Characteristics of the PRIMER imaging}
\subsection{Field Depths}
\label{sec:limdepth}

The global depth in each PRIMER NIRCam mosaic was determined from blank sky fluctuations measured directly on the reduced mosaics. Blank sky regions were identified by constructing a segmentation map from the science mosaics. An initial background model was estimated on $32$--$64$ pixel grids using a biweight estimator with iterative sigma-clipping to suppress sources and artifacts. Sources were then detected on the background-subtracted images using a $2\sigma$ threshold and a minimum-area criterion, and the resulting segmentation map was used to mask all detected sources as well as pixels flagged with invalid data values. Only unmasked pixels were treated as blank sky.

A set of $N \approx 10^{5}$ circular apertures was then placed at random positions across the mosaic, requiring that each aperture lie fully within blank sky and remain at least one aperture radius from the field boundaries. An aperture radius of $r = 0\farcs15$ (corresponding to a $0\farcs30$ diameter) was adopted in order to characterize the global depth. The PRIMER NIRCam mosaics are calibrated in surface brightness units of MJy\,sr$^{-1}$. For each aperture the summed surface brightness flux was used to compute the AB magnitude via
\begin{equation}
m_{\mathrm{AB}} = 28.086521 - 2.5\,\log_{10}(F_{\mathrm{ap}}),
\end{equation}
where $F_{\mathrm{ap}}$ is the summed flux density within the aperture and 28.086521 is the effective AB zeropoint appropriate for the mosaic pixel scale and surface brightness units.

The aperture flux distribution was used to estimate the blank sky noise and a robust $1\sigma$ flux uncertainty was obtained from the standard median absolute deviation (1.4816$\times$MAD) of the aperture distribution after applying iterative $3\sigma$ rejection to suppress contamination from undetected sources and residual artifacts. A $5\sigma$ flux threshold was therefore defined as $F_{5\sigma} = 5\,\sigma_{F}$ and converted to an AB limiting magnitude using the same zeropoint convention. A point source aperture correction was finally applied to convert the $0\farcs30$ aperture limit to a total flux limit.

With this procedure we measured the blank sky noise directly from the science mosaics which naturally incorporates spatially correlated noise, residual background structure, detector artifacts, and reduction systematics. The resulting values represent a global $5\sigma$ point-source limiting magnitude for a $0\farcs30$ diameter aperture in the native (non--PSF matched) PRIMER NIRCam mosaics. The derived global depths for all eight PRIMER filters are shown in Table \ref{tab:global_depths}.

For MIRI, two methods were used. The first method is analogous to the one described above, i.e., the scatter of the flux in circular apertures randomly-placed throughout the mosaic but avoiding detected sources and the edges of the mosaic. The second method was described in \citet{2008ApJ...675..234P} and also used by \citet[][where quantitative characterization of the method is presented for {\it JWST} images]{2023ApJ...951L...1P,2025ApJ...991..179P}. Briefly, the method constructs artificial apertures of a given size by randomly selecting non-contiguous pixels (separated by more than 5 pixels from any other entering the statistics calculation) in regions marked as background after masking sources. The sizes of those apertures were selected to be 0.3\arcsec\, and 0.5\arcsec\, (radius) for F770W and F1800W, respectively, chosen to enclose a similar encircled energy (around 60\%). The whole procedure ensures that all the pixels included in the noise calculation are independent, and not affected by correlated noise. Both algorithms provided similar depths, within 0.1~mag. The quoted depths in Table~\ref{tab:global_depths} have been corrected for the limited aperture size using the PSF encircled energies provided by the {\it JWST} pipeline {\it apcorr} reference files for pmap jwst 1535.pmap.

\begin{deluxetable*}{lcc}
\tablecaption{The derived 5$\sigma$ global depths for the PRIMER NIRCam and MIRI imaging in the COSMOS \& UDS fields. All NIRCam depths (given in AB mag) have been measured in 0.3$\arcsec$ diameter apertures on the images and then corrected to total assuming a point-source correction. As noted in the Table footnote, larger apertures were used to establish the depth of the MIRI imaging. \label{tab:global_depths}}
\tablecolumns{3}
\tablehead{
Filter & \multicolumn{2}{c}{5$\sigma$ Depths} 
}
\startdata
\hline
 & \textbf{COSMOS} & \textbf{UDS}  \\
\hline
F090W & 27.7 & 27.4 \\
F115W & 27.9 & 27.5 \\
F150W & 28.1 & 27.7 \\
F200W & 28.2 & 27.8 \\
F277W & 28.6 & 28.3 \\
F356W & 28.8 & 28.3 \\
F410M & 28.1 & 27.7 \\
F444W & 28.4 & 27.9 \\
F770W\tablenotemark{a} & 25.7 & 25.2\\
F1800W\tablenotemark{b} & 22.5 & 21.8\\
\enddata
\tablenotetext{a}{Measured in a circular r=0.3\arcsec\, aperture, $\sim60$\% encircled energy.}
\tablenotetext{b}{Measured in a circular r=0.5\arcsec\, aperture, $\sim60$\% encircled energy.}
\end{deluxetable*}

\subsection{Spatially Resolved NIRCam Limiting Magnitude Maps}
\label{sec:cell_depths}

\begin{figure}[h]
    \centering
    \includegraphics[width=\linewidth]{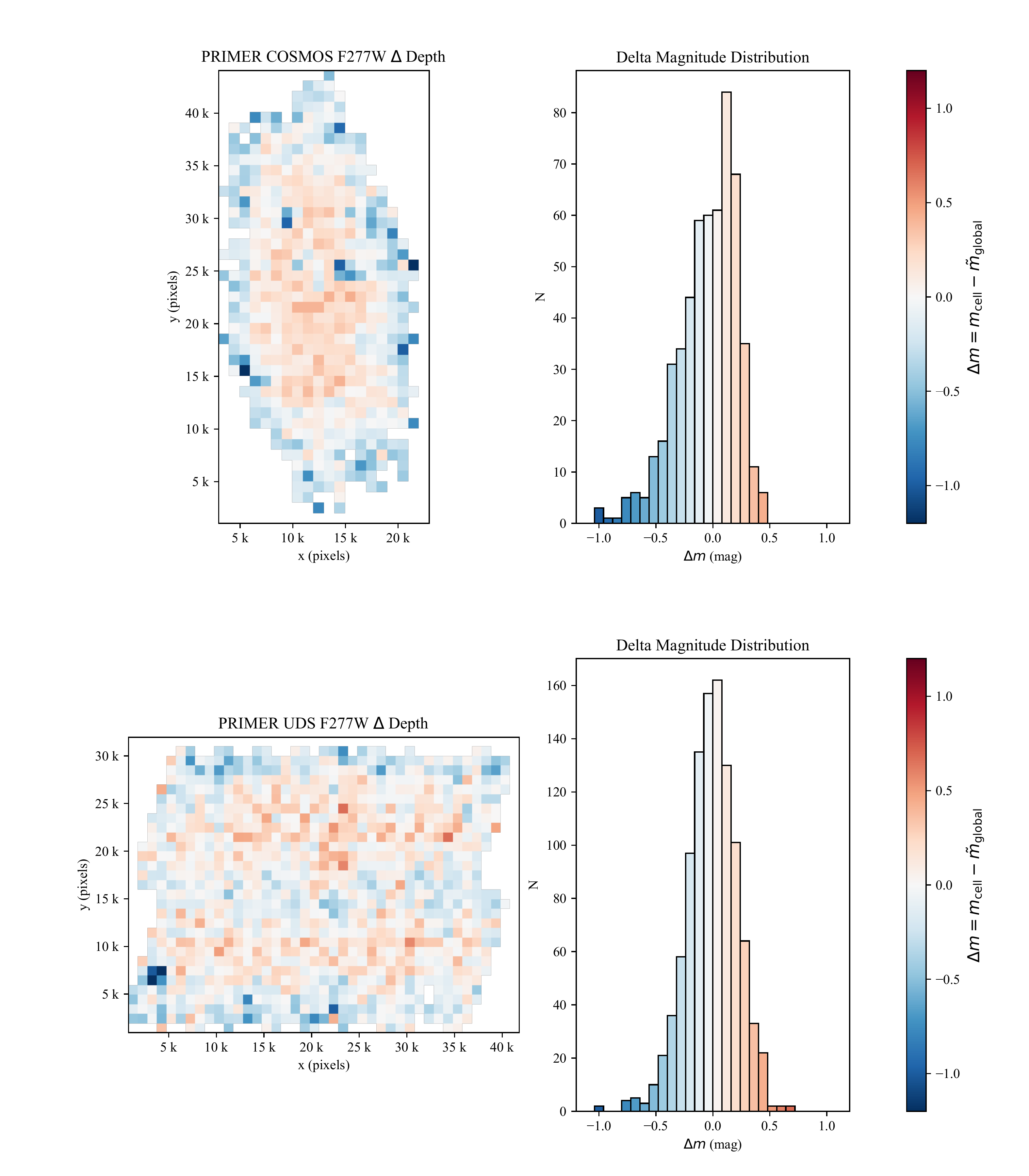}
    \caption{
    The spatial variation of the F277W $5\sigma$ depth across the PRIMER COSMOS (left) and UDS (right) NIRCam mosaics. Each cell shows the difference between the local limiting magnitude and the global field value, $\Delta m = m_{\mathrm{cell}} - m_{\mathrm{global}}$  with an accompanied histogram, such that negative values indicate locally shallower depth and positive values indicate deeper regions. Dark blue cells generally correspond to areas containing bright stars or one or more large galaxies, which elevate the local background variance and suppress the achievable depth.
    }
\label{fig:depth}
\end{figure}

While a single global limiting magnitude characterizes the average sensitivity of a field, it can be a poor description of the true depth across the PRIMER NIRCam mosaics. The NIRCam imaging depth varies substantially on arcminute scales owing to variations in exposure coverage, detector gaps, dithering patterns, and the presence of bright stars or extended galaxies, all of which modify the effective background noise. We therefore constructed spatially resolved limiting magnitude maps in order to quantify the depth variations at fixed spatial resolution, as described below and illustrated in Figure \ref{fig:depth}.

To accomplish this, each mosaic was tessellated into a regular grid of square cells. The default configuration adopted a cell size of $1000\times1000$~pixels ($30\arcsec\times30\arcsec$), although other cell sizes were tested and yield consistent results. Within each cell, blank sky pixels were identified using the segmentation map described in Section~\ref{sec:limdepth}, and $N\sim10^{3}$ circular blank sky apertures with a diameter of $0\farcs3$ were placed at random positions that avoided detected sources, saturated pixels, and the cell boundaries.

For each cell, the blank sky $1\sigma$ aperture noise was estimated from the standard MAD of the aperture flux distribution after $3\sigma$ iterative rejection. A cell-based $5\sigma$ limiting magnitude was therefore defined as
\begin{equation}
    m_{5\sigma,\mathrm{cell}} = 28.086521 - 2.5\log_{10}(5\,\sigma_{F,\mathrm{cell}}),
\end{equation}
and corrected to total flux using point-source aperture corrections. Cells containing too few valid blank-sky apertures or dominated by masked pixels were flagged and excluded.

The resulting cell-based limiting magnitudes were combined to form a two-dimensional map of depth across each field. To highlight spatial variations, we also computed differential depth maps of the form
\begin{equation}
    \Delta m = m_{5\sigma,\mathrm{cell}} - m_{5\sigma,\mathrm{global}},
\end{equation}
where $m_{5\sigma,\mathrm{global}}$ is the global limiting magnitude for the field. Negative values (bluer colors in the figures) correspond to cells that are shallower than average, while positive values identify regions where the depth is deeper. Cells that are unusually shallow are commonly associated with bright stars or extended galaxies that elevate the local background variance and suppress the achievable point-source sensitivity.

\subsection{NIRCam photometric Consistency}

In order to validate the photometric consistency in the two PRIMER fields we opted to perform a direct comparison of the PRIMER COSMOS and UDS reductions with an alternative reduction made available through the Dawn {\it JWST} Archive (DJA) which uses the \textsc{grizli}\footnote{\url{https://github.com/gbrammer/grizli}} pipeline \citep{brammer_2023_8370018} to process \jwst{} and \hst{} imaging and spectroscopy datasets.

First, we begin by producing another set of mosaics that match both the dimensions and pixel scale of the DJA mosaics which are resampled at 0.04$\arcsec$/pixel scale and have different dimensions than the PRIMER reductions. We also convert the BUNIT from MJY/sr surface brightness flux to nJy/pixel which matches the DJA mosaics. This allows one to then generate a catalog for each filter using Source Extractor (v2.28.2) in dual image mode, where we use the DJA F277W mosaic as the detection image for each individual filter catalog. We then measure the flux in a $1\farcs0$ diameter circular aperture for each detected source and compute the AB magnitude via

\begin{equation}
m_{\mathrm{AB}} = 28.9 - 2.5\,\log_{10}(F_{\mathrm{ap}}),
\end{equation}

\vspace*{0.05in} 

\subsubsection{Comparison to the DJA PRIMER NIRCam Reductions}

Here we compared the PRIMER F277W photometry using the above catalogs derived from the \pencil{} reductions to the publicly released Dawn \jwst{} Archive (DJA) PRIMER reductions, which were generated using the \textsc{grizli} pipeline. Both pipelines are built on top of the \jwst{} calibration pipeline and therefore share the same fundamental detector level calibration steps, including reference file application, ramp fitting, flat fielding, and photometric calibration. The primary methodological difference between the two reductions occurs in the image combination stage, where the DJA reductions employ the \textsc{drizzlepac} implementation of the drizzle algorithm originally developed for \textit{HST}, while the \pencil{} pipeline uses the \jwst{} pipeline resampling framework optimized for NIRCam mosaics.

\begin{figure}[h]
    \centering
    \includegraphics[width=\linewidth]{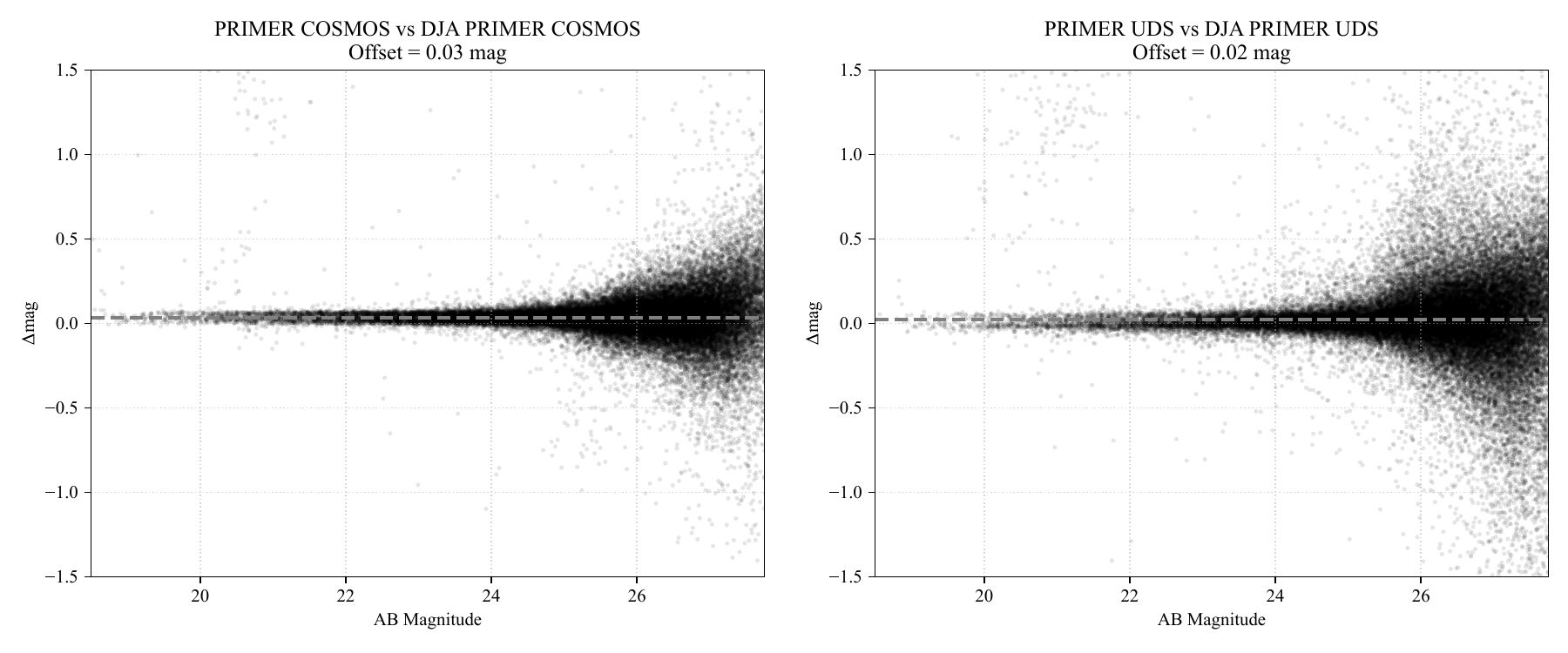}
    \caption{
    Comparison of the $1\farcs0$ diameter circular aperture photometry between the PRIMER NIRCam F277W reductions produced with the \pencil{} pipeline and the DJA PRIMER reductions generated using the \textsc{grizli} pipeline. The panels show matched source magnitude differences for the COSMOS (left) and UDS (right) fields as a function of \pencil{} magnitude (not corrected to total). The median offsets are approximately 0.03 mag in COSMOS and 0.02 mag in UDS, with scatter increasing toward fainter magnitudes as expected from photometric noise. Both reductions are based on the \jwst{} calibration pipeline; however, differences in the final mosaic construction (including drizzle implementation, kernel choice, pixel fraction, and weight map propagation) can introduce systematic flux-scale differences at the few-percent level. The observed offsets correspond to flux differences of approximately 2--3\% and are consistent with expectations for independent reductions of deep \jwst{} mosaics.
    }
\label{fig:phot}
\end{figure}

The comparison of matched source photometry between the two reductions is shown in Figure \ref{fig:phot} for the COSMOS and UDS PRIMER fields in the F277W filter. The distributions of magnitude residuals are broadly consistent with Gaussian scatter about a small systematic offset. In the UDS field, the median offset between the \pencil{} and DJA photometry is approximately 0.02\,mag (right panel). In the COSMOS field, the offset is slightly larger, approximately 0.03\,mag (left panel). In both fields, the residuals are centered close to zero with increasing scatter toward fainter magnitudes, consistent with noise dominated photometric uncertainties.

%\vspace*{0.5in}

Offsets at the level of 0.02--0.03\,mag are expected given differences in the final resampling and mosaic construction methodology. The use of \textsc{drizzlepac} in the DJA reductions introduces subtle differences in effective point-spread function shape, correlated noise properties, and pixel weight normalization relative to the \jwst{} native resampling used in \pencil{}. In particular, small differences in drizzle kernel choice, pixel fraction, and weight-map construction can modify the effective flux normalization at the percent level, which corresponds directly to offsets of order a few hundredths of a magnitude.

Additional contributors to the observed offsets may include differences in background estimation and subtraction strategy. The \pencil{} pipeline employs background modeling optimized for large area extragalactic mosaics and explicitly accounts for spatially varying low surface brightness structure, while \textsc{grizli} uses a background treatment tuned for general purpose imaging products using the \textsc{drizzlepac} \texttt{AstroDrizzle} module. Differences in how residual large scale background structure is handled can shift faint source photometry at the level of $\sim$1--2\%.

A further source of systematic differences arises from correlated noise. Drizzle based resampling modifies the noise covariance between neighboring pixels, which affects aperture photometry and flux uncertainty estimates in a way that depends on the exact drizzle parameters. Even when weight maps are propagated correctly, differences in noise correlation can bias empirical depth and flux measurements slightly if not treated identically between reductions.

Importantly, the magnitude offsets do not show strong magnitude dependence over the range where the photometry is signal-to-noise dominated, suggesting that the differences are largely flux differences rather than background subtraction or nonlinearity effects. The increase in scatter at faint magnitudes is consistent with the expected increase in photometric noise and does not indicate a systematic divergence between the reductions.

Overall, the observed offsets of 0.02--0.03\,mag between the \pencil{} and DJA NIRCam reductions are well within the expected systematic uncertainty budget for independent reductions of \jwst{} deep field mosaics. These differences correspond to flux scale variations of approximately 2--3\%, which is comparable to uncertainties introduced by resampling choices, aperture corrections, and background subtraction. We therefore conclude that the \pencil{} and DJA photometric calibrations are consistent at the few percent level.

\newpage

\section{PRIMER NIRCam and MIRI Data release: technical details}
\label{sec: release}

The {\it JWST} PRIMER imaging products will be released as HLSP through the MAST archive. The release will provide science-ready imaging of the COSMOS and UDS fields designed to support a broad range of extragalactic studies and to provide a uniform foundation for future analyses of the PRIMER observations.

For each field, the primary {\it JWST} deliverables consist of one science mosaic per filter, including the eight NIRCam bands F090W, F115W, F150W, F200W, F277W, F356W, F410M, and F444W and the two MIRI bands F770W and F1800W. All mosaics are placed on a common astrometric reference frame tied to Gaia DR3. The NIRCam imaging products have a common pixel scale of 30\,mas while the MIRI imaging is 60\,mas, facilitating direct multi-band comparisons and the construction of matched photometric catalogs.

An additional component of the release will be inclusion of {\it HST} imaging covering the PRIMER NIRCam footprints. Existing ACS/WFC and WFC3/UVIS/IR observations have been reprocessed and combined into mosaics that are matched in pixel scale, dimensions, orientation, and astrometric reference frame to the corresponding {\it JWST} products. These matched {\it HST} mosaics extend the wavelength coverage of the PRIMER dataset and allow the {\it HST} and {\it JWST} imaging to be used together without requiring users to perform additional image registration or resampling.

These data products provide a uniform, multi-wavelength imaging dataset spanning the optical through mid-infrared, including approximately 157 and 281\,arcmin$^2$ of NIRCam coverage in COSMOS and UDS, respectively, and approximately 121 and 151\,arcmin$^2$ of MIRI coverage. An area of approximately 230\,arcmin$^2$ has overlapping NIRCam and MIRI observations, providing 10 bands of {\it JWST} imaging coverage. By providing consistently processed, astrometrically aligned, and readily accessible {\it JWST} and {\it HST} imaging through MAST, the PRIMER HLSP release is intended to minimize the additional processing required by users and maximize the scientific utility of the survey.

The PRIMER dataset also has substantial long term legacy value. COSMOS and UDS are among the most extensively studied extragalactic survey fields, with a wealth of complementary imaging, spectroscopy, and multi-wavelength observations accumulated over several decades. The combination of deep {\it JWST} NIRCam and MIRI imaging with matched {\it HST} observations provides a powerful resource for studies ranging from the earliest galaxies and the evolution of galaxy populations to stellar populations, dust-obscured systems, and active galactic nuclei. The uniform processing and common astrometric framework will also facilitate the incorporation of future observations of these fields, allowing the PRIMER products to serve as a reference dataset for subsequent programs undertaken with {\it JWST} and other facilities. The public release of these science-ready products therefore extends the impact of PRIMER well beyond its original science goals and provides a lasting community resource for future extragalactic research.

\vspace*{0.5cm}

\section{Summary}
\label{sec:summary}

We have presented the reduction, validation, and public release of the \textit{JWST} PRIMER NIRCam and MIRI imaging datasets, one of the first large-area, deep extragalactic imaging surveys conducted with \textit{JWST}. PRIMER delivers homogeneous multi-filter near-mid infrared imaging across the COSMOS and UDS extragalactic legacy fields, providing a unique combination of depth, wavelength coverage, and survey area. The resulting imaging dataset enables statistically robust studies of galaxy evolution, black-hole growth, and dust-obscured star formation across a broad range of cosmic epochs, including the first billion years of cosmic history. 

The PRIMER NIRCam mosaics were processed using the \pencil{} NIRCam image reduction pipeline, which builds upon the standard \textit{JWST} calibration pipeline while incorporating survey optimized processing designed for large area extragalactic imaging. These additional steps include improved mitigation of detector systematics, refined background modeling across wide mosaics and optimized image resampling. The processing was designed to produce uniform photometric calibration, stable astrometric alignment, and consistent PSF characterization across the full survey footprint.

The PRIMER MIRI data were reduced with the Rainbow {\it JWST} pipeline which uses the official {\it JWST} pipeline as the base, but adds several offline bespoke procedures to improve the quality of the final MIRI mosaics. 

We characterized the depth and noise properties of the mosaics using both global and spatially resolved approaches. Global $5\sigma$ point source limiting magnitudes were derived from large ensembles of blank sky apertures, while spatial variations in depth were quantified using cell based limiting magnitude maps. These measurements demonstrate that the PRIMER mosaics exhibit spatial depth variations driven primarily by exposure coverage, background structure, and the presence of bright stars or extended galaxies. The cell based depth maps provide an important complement to global depth estimates and enable more accurate modeling of survey completeness and photometric uncertainties.

We also performed extensive internal and external validation of the PRIMER photometry. Comparisons to independent reductions of the same data, including products released through the DJA, demonstrate photometric consistency at the few percent level. Small systematic differences between reductions are consistent with expected variations introduced by differences in resampling methods and background subtraction.

The fully processed PRIMER NIRCam and MIRI mosaics and associated data products have been delivered to the MAST as a HLSP. The released data products include science mosaics and weight maps products, and supporting documentation describing the reduction methodology and data quality characteristics. Additionally, matched (in dimensions and scale) HST ACS/WFC and WFC3/UV/IR mosaics. STSci's HLSP archive ensures long term accessibility and usability of the data by the community, enabling reproducible analysis and facilitating integration with other \textit{JWST} and legacy multi-wavelength surveys.

The PRIMER HLSP represents a foundational data set for extragalactic science in the \textit{JWST} era. Its combination of depth, area, and wavelength coverage provides a critical bridge between ultra deep small area surveys and wide area surveys, and provides a rich source of targets for future spectroscopic follow up with \textit{JWST} and ground-based facilities (in both hemispheres). The public availability of these uniformly processed data products ensures that PRIMER will serve as a legacy imaging resource for studies of galaxy formation and evolution for many years to come.

\vspace*{0.2in}

\section*{Acknowledgements}

JSD and DJM acknowledge the support of the Royal Society through the award of a Royal Society Professorship to JSD. RJM acknowledges the support of the UK Science and Technology Facilities Council (STFC).
RAAB acknowledges support from an STFC Ernest Rutherford Fellowship (grant number ST/T003596/1).  ACC acknowledges support from a UKRI Frontier Research Grantee Grant (PI Carnall; grant reference EP/Y037065/1). FC acknowledges support from a UKRI Frontier Research Guarantee Grant (PI Cullen; grant reference: EP/X021025/1). SK acknowledges funding via STFC Small Grant ST/Y001133/1.
PD warmly acknowledges support from an NSERC discovery grant (RGPIN-2025-06182). CAP acknowledges the support from the Science and Technology Facilities Council (STFC) via grants ST/W507441/1 and ST/Y000951/1. MS acknowledges support from the European Research Commission Consolidator Grant 101088789 (SFEER), from the CIDEGENT/2021/059 grant by Generalitat Valenciana, and from project PID2023-149420NB-I00 funded by MICIU/AEI/10.13039/501100011033 and by ERDF/EU. JP and TVT acknowledge financial support from the UK Science and Technology Facilities Council (STFC), and the UK Space Agency. The Cosmic Dawn Center (DAWN) is funded by the Danish National Research Foundation under grant DNRF140.

This work is based on observations made with the NASA/ESA/CSA James Webb Space Telescope. The data were obtained from the Mikulski Archive for Space Telescopes at the Space Telescope Science Institute, which is operated by the Association of Universities for Research in Astronomy, Inc., under NASA contract NAS 5-03127 for JWST. These observations are associated with the JWST GO Program 1837. The authors acknowledge the use of the University of California Santa Cruz (UCSC) high-performance computer \textit{lux} funded by NSF MRI grant AST 1828315, installed at the UCSC Data Center. Some of the data products used herein were retrieved from the Dawn JWST Archive (DJA). DJA is an initiative of the Cosmic Dawn Center (DAWN), which is funded by the Danish National Research Foundation under grant DNRF140.

For the purpose of open access, the authors have applied a Creative Commons Attribution (CC BY) licence to the Author Accepted Manuscript version arising from this submission.

\facilities{JWST (NIRCam) JWST (MIRI) HST (ACS), MAST (JWST, HST)}

\newpage

\appendix{}
\section{Artifacts in Individual NIRCam Exposures}
\label{app:artifacts}

Several visits (as noted in Table \ref{tab:issues}) in the PRIMER UDS field exhibit low level linear light streaks that extend across large fractions of both the SW and LW detectors. These features are likely a result of scattered light from the bright binary star \textbf{Mira} (Omicron Ceti) in the constellation Cetus which is $\sim$2.3 degrees away from the UDS field. If uncorrected, such streaks introduce spatially correlated background structure that can bias background estimation, source detection, and photometry in the final mosaics.

To mitigate these artifacts, we implemented a custom correction procedure that operates on individual sky subtracted NIRCam exposures prior to final mosaicking. The method is designed to isolate and remove the large scale streak signal while preserving astrophysical sources and small scale background structure.

For each affected exposure, an intermediate resampled image was first generated using the \textit{JWST} \texttt{calwebb\_image3} pipeline, with astrometric alignment and outlier detection disabled. The resampling step was performed using a fixed rotation angle appropriate for each visit, ensuring a consistent orientation of the streaks across exposures. Source detection was then performed on the resampled image using a high significance threshold, and all detected sources were masked. The remaining unmasked pixels were assumed to represent the background signal, including the streak artifact.

\begin{figure}[h]
    \centering
    \includegraphics[width=\linewidth]{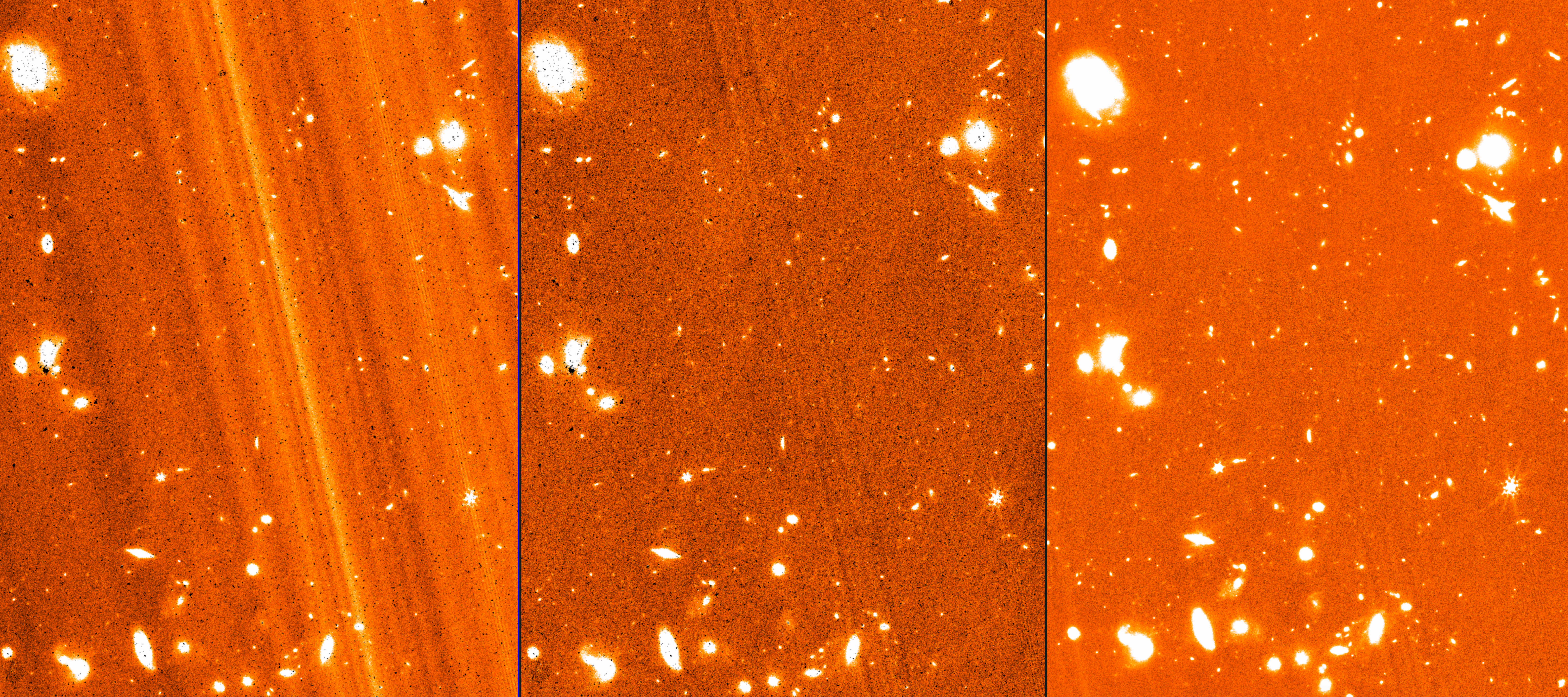}
	\caption{
	Example of streak artifact mitigation in an individual PRIMER NIRCam exposure. 
	\textit{Right:} An exposure exhibiting low level linear streaks across the detector. 
	\textit{Center:} The same exposure after application of the streak removal procedure described in Appendix~\ref{app:artifacts}, in which a median streak model is derived from source masked pixels and subtracted in the native detector frame. \textit{Left:} The same region in the final combined mosaic image. Although some residual streak structure remains, the correction significantly improves background uniformity.
	}
    \label{fig:streaks}
\end{figure}

A one dimensional median profile was computed along the detector axis perpendicular to the streak direction by taking the median of the masked image along image rows. This median profile was then expanded to a two-dimensional model representing the spatial structure of the streak artifact across the full exposure. To apply this model in the native detector frame of the original exposure, the streak model was resampled back to the original image coordinate system using STSci's Python \texttt{gWCS} and \texttt{drizzle} packages, ensuring an accurate mapping between the resampled and native pixel grids. The resulting streak model was then subtracted from the original sky subtracted exposure. See Figure \ref{fig:streaks}.

In the PRIMER COSMOS field, four visits were affected by strong, wisp-like scattered light artifacts in both the SW and LW exposures. These features are likely caused by a transient solar system object passing near the field of view. The morphology of these artifacts differs from the typical wisp patterns discussed in Section~\ref{sec:rmwisp}. Owing to the limited number of dithered exposures, it was not possible to construct reliable artifact templates. For exposures affected by these features, we therefore defined polygonal regions identifying the contaminated areas and flagged all pixels within these regions with the \texttt{DO\_NOT\_USE} flag in the image data quality (DQ) arrays. These flagged pixels are subsequently ignored during the resampling stage when constructing the final imaging mosaics.

\section{Derived photometric offsets between the NIRCam A \& B modules and detectors}
\label{app:aboffset}

During the processing of the PRIMER NIRCam imaging, we identified small but systematic photometric differences between the two NIRCam modules and their individual detectors. These differences, which are filter dependent, can introduce spatial variations in the photometric zeropoints across the final mosaics. To improve the photometric uniformity of the PRIMER dataset, we quantified these relative offsets and applied multiplicative corrections to the individual calibrated exposures prior to mosaic construction.

To characterize the photometric offsets, we constructed independent mosaics for each filter using observations of the PRIMER UDS field. For the long-wavelength (LW) channel, which consists of a single detector in each of the two NIRCam modules, separate mosaics were generated for modules A and B. For the short-wavelength (SW) channel, individual mosaics were constructed for each of the eight detectors (A1--A4 and B1--B4). The mosaics were generated on a common astrometric reference frame and pixel grid to facilitate direct comparisons of the photometry of sources in regions of overlapping coverage.

Source detection and photometry were performed using \texttt{SExtractor} in dual-image mode, adopting the module A mosaic as the detection image for the LW channel and the detector A1 mosaic as the detection image for the SW channel. This approach ensures that photometric measurements are made at consistent source positions and with identical apertures in the corresponding mosaics, thereby minimizing differences arising from independent source detection and aperture placement.

\subsection{Long-Wavelength Channel}

\begin{figure}[h]
    \centering
    \includegraphics[width=\linewidth]{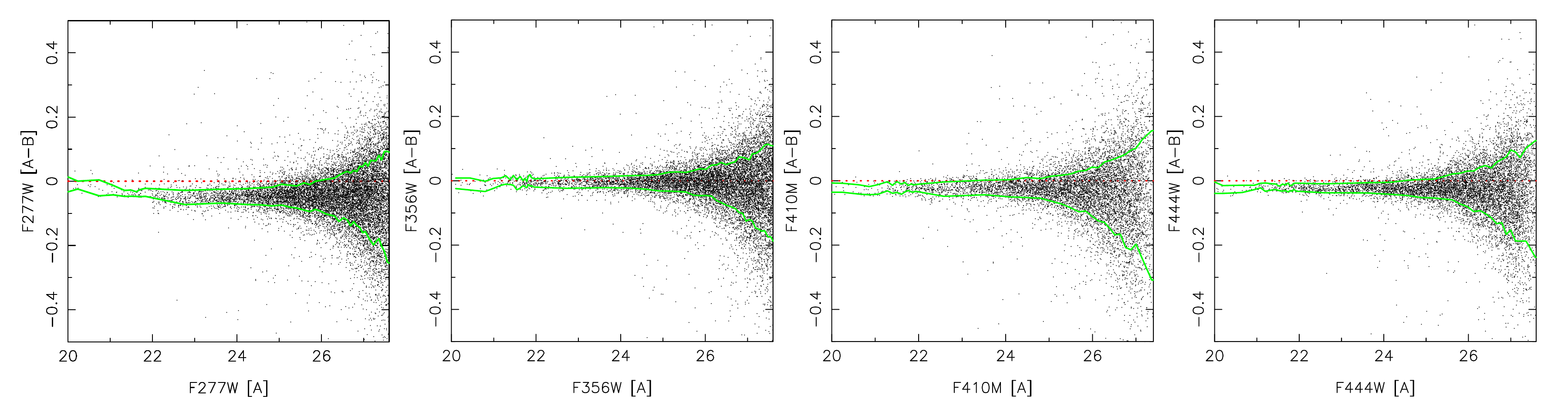}
	\caption{
    Comparison of the photometry in an aperture of 10 pixels diameter for the sources detected in mosaics constructed with data taken separately with NIRCam LW modules A and B. A running median and scatter around it ($\pm1-\sigma$) are calculated for each filter to correct the photometric calibration of each detector. Differences in the offsets of $<0.01$~mag are found for other aperture sizes between 5 and 15 pixels. The final offsets applied to the LW data are given in Tables~\ref{tab:taboffsets_lw} and the measured offsets and the adopted scale factors for the SW data are given in Table~\ref{tab:taboffsets_sw}.
	}
    \label{fig:aboffsets}
\end{figure}

Figure~\ref{fig:aboffsets} shows the differences in the measured AB magnitudes between modules A and B for each of the four LW filters. The photometry was measured using circular apertures with a diameter of 10 pixels (0\farcs30). The running median and the associated $1\sigma$ scatter are shown as a function of source magnitude. Comparisons using aperture diameters ranging from 5 to 15 pixels yielded differences in the measured offsets of less than 0.01~mag, indicating that the derived corrections are relatively insensitive to the choice of aperture size.

The photometric offset between the two modules is defined as \begin{equation} \Delta m_{\mathrm{AB}} = m_{\mathrm{A}} - m_{\mathrm{B}}, \end{equation} where $m_{\mathrm{A}}$ and $m_{\mathrm{B}}$ are the measured AB magnitudes in the module A and B mosaics, respectively.

Rather than adopting one module as the photometric reference, we distribute the correction equally between the two modules in magnitude space, thereby retaining the mean photometric zeropoint of the two detectors. The corresponding multiplicative scale factors are given by \begin{equation} S_{\mathrm{A}} = 10^{0.4(\Delta m_{\mathrm{AB}}/2)} \end{equation} and \begin{equation} S_{\mathrm{B}} = 10^{-0.4(\Delta m_{\mathrm{AB}}/2)}. \end{equation}

The measured photometric offsets range from $-0.004$~mag in F356W to $-0.048$~mag in F277W, corresponding to relative flux differences of approximately 0.4\%--4.5\%. The largest offset is found in F277W, requiring adjustments of approximately 2.2\% to the photometric scaling of each module. The measured offsets and the adopted multiplicative scale factors are listed in Table~\ref{tab:taboffsets_lw}.

\subsection{Short-Wavelength Channel}

For the SW channel, the presence of four detectors in each NIRCam module requires a detector dependent approach to the photometric calibration. We adopted detector A1 as the photometric reference and measured the relative offsets between A1 and each of the remaining seven detectors (A2--A4 and B1--B4) independently for each filter.

The photometric offset for detector $i$ is defined as \begin{equation} \Delta m_i = m_i - m_{\mathrm{A1}}, \end{equation} with the corresponding multiplicative scale factor given by \begin{equation} S_i = 10^{0.4\Delta m_i}. \end{equation} By definition, the scale factor for detector A1 is unity for all SW filters. We remark that not all detectors overlap with A1, so the offsets applied were estimated with pairs of detectors that eventually linked the relative calibration to the fiducial detector (A1).

The measured photometric offsets exhibit both detector and filter dependencies, ranging from $-0.022$ to $+0.029$~mag. Although the offsets are generally small, they correspond to relative flux differences of up to approximately 2.7\%. The measured offsets and the corresponding multiplicative scale factors for each detector and filter are presented in Table~\ref{tab:taboffsets_sw}.

\subsection{Application of the Photometric Corrections}

The derived multiplicative scale factors were applied to the individual calibrated NIRCam exposures according to their filter, module, and detector prior to their combination into the final PRIMER mosaics. Applying these corrections at the individual exposure level minimizes spatially dependent photometric discontinuities associated with the different detectors and improves the consistency of the photometry across regions of overlapping coverage.

These corrections are intended to improve the internal photometric consistency of the NIRCam imaging rather than to establish an independent absolute photometric calibration. While the corrections are typically at the percent level, they are important for ensuring uniform photometry across the large PRIMER mosaics, particularly for the construction of multi-wavelength photometric catalogs and the subsequent determination of galaxy colors, photometric redshifts, and stellar population properties.

\begin{deluxetable*}{lccc}
\tablecaption{The AB-mag photometric offsets found between the A \& B modules for the long wavelength filters are shown in column two. The last two columns show the multiplicative scale factors applied individual images to correct for the photometric offset between the two detectors. \label{tab:taboffsets_lw}}
\tablecolumns{4}
\tablehead{
\colhead{Filter} & \colhead{Offset [mag]} & \colhead{Module A} & \colhead{Module B}
}
\startdata
\hline
\multicolumn{4}{c}{\textbf{Long Wavelength Channel}} \\
\hline
F277W & $-$0.048 & 0.978 & 1.022 \\
F356W & $-$0.004 & 0.998 & 1.002 \\
F410M & $-$0.022 & 0.990 & 1.011 \\
F444W & $-$0.023 & 0.989 & 1.011 \\
\enddata
\end{deluxetable*}

\begin{deluxetable*}{lcccc}
\tablecaption{The ABmag photometric offsets and scale factors for the short wavelength A \& B modules \label{tab:taboffsets_sw}}
\tablecolumns{5}
\tablehead{
\colhead{Detector} & \colhead{F090W} & \colhead{F115W} & \colhead{F150W} & \colhead{F200W}
}
\startdata
\hline
\multicolumn{5}{c}{\textbf{Short Wavelength Channel Offsets [mag]}} \\
\hline
A1 & 0 & 0 & 0 & 0 \\
A2 & -0.021 & -0.007 & -0.009 & -0.020 \\   
A3 & +0.022 & +0.015 & +0.025 & +0.029 \\   
A4 & -0.006 & -0.010 & +0.002 & +0.003 \\   
B1 & -0.008 & -0.022 & -0.014 & -0.014 \\   
B2 & +0.021 & +0.013 & +0.017 & +0.015 \\   
B3 & +0.021 & +0.010 & +0.008 & +0.013 \\   
B4 & +0.018 & +0.017 & +0.024 & +0.017 \\ 
\hline
\multicolumn{5}{c}{\textbf{Short Wavelength Channel Scale Factors}} \\
\hline
A1 & 1.0 & 1.0 & 1.0 & 1.0 \\
A2 & 0.981 & 0.994 & 0.992 & 0.982 \\
A3 & 1.021 & 1.014 & 1.023 & 1.027 \\
A4 & 0.995 & 0.991 & 1.002 & 1.003 \\
B1 & 0.993 & 0.979 & 0.987 & 0.987 \\
B2 & 1.019 & 1.012 & 1.016 & 1.014 \\
B3 & 1.020 & 1.009 & 1.007 & 1.012 \\
B4 & 1.017 & 1.016 & 1.022 & 1.016 \\
\enddata
\end{deluxetable*}

\clearpage

\bibliography{references.bib}
\bibliographystyle{aasjournal}

\end{document}